\documentclass[
  journal=jpcafh,        
  manuscript=article,    
  layout=twocolumn,    
  articletitle=true,     
  etalmode=truncate,    
  maxauthors=0,         
]{achemso}

\SectionNumbersOn
\usepackage[version=4]{mhchem}
\usepackage{amsmath,amssymb}
\usepackage{bm}
\usepackage[normalem]{ulem} 
\usepackage{siunitx}
\DeclareSIUnit\molecule{molecule}

\usepackage{graphicx}
\usepackage{booktabs}
\usepackage{tabularx}
\usepackage{threeparttable}
\usepackage[svgnames]{xcolor}

\usepackage{hyperref}
\hypersetup{
  colorlinks=true,
  allcolors=black,
  urlcolor=blue
}
\graphicspath{{figures/}}

\newcommand{\MeOH}{\ce{CH3OH}}
\newcommand{\MeO}{\ce{CH3O}}
\newcommand{\form}{\ce{H2CO}}
\newcommand{\HM}{\ce{CH2OH}}
\newcommand{\HCO}{\ce{HCO}}
\newcommand{\water}{\ce{H2O}}
\newcommand{\methyl}{\ce{CH3}}
\newcommand{\methylene}{\ce{CH2}}
\newcommand{\carbene}{\ce{HCOH}}
\newcommand{\mcc}{molecules cm$^{-3}$}
\newcommand{\rate}{cm$^3$ molecule$^{-1}$ s$^{-1}$}
\newcommand{\flux}{molecules cm$^{-3}$ s$^{-1}$}
\newcommand{\mz}{\textit{m}/\textit{z}}

\newcounter{reaction}
\newcommand{\rxnlabel}[1]{%
  \refstepcounter{reaction}%
  \label{#1}%
  \thereaction
}

\newcounter{mainequation}
\renewcommand{\themainequation}{\arabic{mainequation}}

\newcommand{\mainequation}{%
  \refstepcounter{mainequation}%
  \tag{\themainequation}%
}

\author{Kyung Chul Woo}
\altaffiliation{These authors contributed equally.}
\affiliation[Sandia]
{Combustion Research Facility, Sandia National Laboratories, Livermore, California 94551, United States}

\author{Emily K. Hockey}
\altaffiliation{These authors contributed equally.}
\affiliation[UMD]
{Department of Chemistry and Biochemistry, University of Maryland, College Park, Maryland 20742, United States}
\alsoaffiliation{Present address: Air Force Research Laboratory, Air Warfare Directorate, Eglin AFB, Florida 32542, United States}

\author{Nathan McLane}
\affiliation[IPST]
{Institute for Physical Science and Technology, University of Maryland, College Park, Maryland 20742, United States}

\author{David L. Osborn}
\email{dlosborn@ucdavis.edu}
\affiliation[Sandia]
{Combustion Research Facility, Sandia National Laboratories, Livermore, California 94551, United States}
\alsoaffiliation{Department of Chemical Engineering, University of California, Davis, California 95616, United States}

\author{Leah G. Dodson}
\email{ldodson@umd.edu}
\affiliation[UMD]
{Department of Chemistry and Biochemistry, University of Maryland, College Park, Maryland 20742, United States}

\title{Photodissociation of Methanol at 193 nm: The Strongest Bond Breaks}

\abbreviations{AIE, ALS, eBE, eKE, IE, IRF, MPIMS,
ms-PES, PE, PEPICO, PES, PI, ROI, ToF, TR-PEPICO,
VMI, VUV}
\keywords{methanol, photodissociation, reaction kinetics,
photoelectron spectroscopy, free radicals, coincidence spectroscopy}

\begin{document}

\begin{tocentry}

\includegraphics[width=\linewidth]{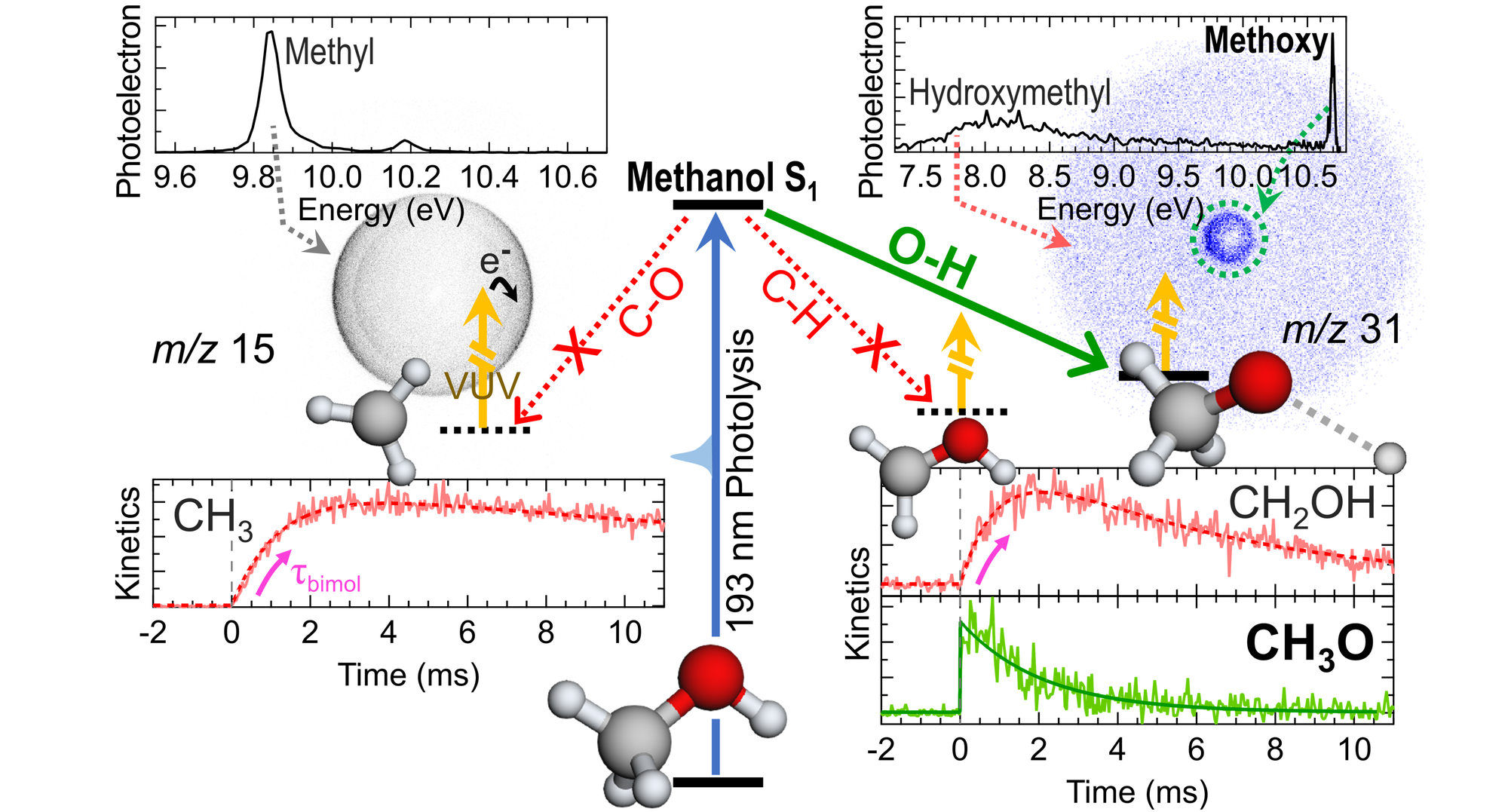}

\end{tocentry}

\begin{abstract}

The ultraviolet photochemistry of methanol under collisional conditions initiates a surprisingly complex network of reactions that has contributed to decades of disagreement over photofragmentation pathways in the smallest alcohol. We investigate the 193-nm photodissociation of gas-phase methanol in a 10-Torr collisional environment using time-resolved photoelectron–photoion coincidence imaging spectroscopy, enabling unambiguous product identification, with 8-$\mu$s time resolution and quantitative concentration measurements for selected species. Our results show that photodissociation of methanol at 193 nm proceeds on a repulsive excited electronic surface, breaking the strongest bond in the molecule to form \ce{CH3O + H} almost exclusively.  We observe both the methoxy radical (\ce{CH3O}) and its structural isomer hydroxymethyl (\ce{CH2OH}).  Their experimental time profiles provide clear evidence that methoxy is a primary photoproduct whereas hydroxymethyl, which could arise from \ce{C-H} bond breaking, is not.  Similarly, we observe significant quantities of the methyl radical (\ce{CH3}), but confirm that it also arises from secondary chemistry and is not evidence for photolytic \ce{C-O} bond breaking.  The formyl radical (HCO) forms promptly, but it arises from secondary photodissociation of \ce{CH3O}. To test our assignments of the primary product channels, we present a chemical kinetic model to compare simulated species time profiles with experiment, obtaining reasonable agreement when seeding the simulation with a 99\% primary photodissociation yield to \ce{CH3O + H}.  We identify other products that have been proposed in previous investigations, including $^3$CH$_2$, H$_2$CO, dimethyl ether, and dimethyl peroxide, and provide clear evidence that they are produced via secondary chemistry dominated by radical--radical reactions. 

\end{abstract}

\section{Introduction} \label{sec:intro}

Methanol occupies a central position in chemical reaction networks that span combustion, atmospheric chemistry, and astrochemistry. As the simplest alcohol, it serves as both a prototype for oxygenated hydrocarbons and a gateway to more complex radical and molecular species. Under collisional conditions, methanol photochemistry initiates dense networks of coupled reactions involving radicals, closed-shell molecules, and transient intermediates whose fates are governed not only by primary dissociation pathways but also by rapid secondary chemistry. Understanding how such networks evolve in time is a persistent challenge, particularly under collisional conditions when using a measurement technique that cannot disentangle prompt primary photoproduct formation from subsequent reactions.

The ultraviolet photodissociation of gas-phase methanol has been investigated for decades using an increasingly diverse array of experimental and theoretical techniques.\cite{porter_photochemical_1959,hagege_photochimie_1965,hagege_collision-induced_1968,herasymowych_pressure_1973,jackson_multiphoton_1978,kassab_theoretical_1983,buenker_photolysis_1984,satyapal_dissociation_1989,wen_photodissociation_1994,harich_photodissociation_1999,lee_distributions_2004,oberg_formation_2009,widicus_weaver_laboratory_2017,kayanuma_theoretical_2019,panajapo_mechanisms_2020,yocum_sublimation_2021,cigrang_modeling_2024,hockey_direct_2024,houston_calculations_2024} Early studies established that photoproduct distributions  depend sensitively on excitation energy, pressure, and environment. At 193 nm (6.42 eV), excitation is to the broad lowest-energy absorption band primarily associated with an $n\rightarrow 3s$ Rydberg transition. Along the \ce{O-H} stretching coordinate, the first excited diabatic state has $n \rightarrow \sigma_{\ce{O-H}}^\ast$ dissociative character, making \ce{O-H} bond cleavage favorable, whereas the accessible diabatic states along the \ce{C-O} or \ce{C-H} coordinate remain bound.\cite{buenker_photolysis_1984,kayanuma_theoretical_2019,
panajapo_mechanisms_2020,cigrang_modeling_2024} As a result, \ce{CH3O + H} is generally considered to be the dominant primary photofragmentation channel at 193~nm. Here we use ``primary'' to denote products of unimolecular one-photon photodissociation. Direct H-atom measurements on $<100$ ns timescales, together with significantly anisotropic H-atom translational energy distributions, provide strong evidence for prompt  \ce{O-H} cleavage on a timescale less than a rotational period of methanol ($<1$ ps).\cite{satyapal_dissociation_1989,wen_photodissociation_1994,lee_distributions_2004} Recent quantum-dynamics calculations similarly predict rapid dissociation, largely forming \ce{CH3O + H} on the $<100$ fs timescale.\cite{cigrang_modeling_2024} 

Although \ce{CH3O + H} is frequently implicated as the dominant photofragmentation channel at 193~nm, the identities and branching fractions of the supposed remaining primary products are considerably less well established. Early bulk photolysis experiments at 184.9~nm and $\geq 10$ Torr pressures inferred approximate branching fractions of 75 \% for the combined \ce{CH3O + H} and \ce{CH2OH + H} channels, 20 \% for \ce{H2CO + H2}, and 5 \% for \ce{CH3 + OH}, based on analysis of stable end products following photolysis.\cite{hagege_photochimie_1965,hagege_collision-induced_1968} In contrast, Satyapal et al. reported H-atom measurements at 193~nm in the absence of collisions, measuring a quantum yield of $0.86\pm0.10$ for H atoms, assigned to prompt \ce{O-H} bond cleavage, without constraining the identities or yields of the remaining products.\cite{satyapal_dissociation_1989} From experiments on \ce{CD3OH}, these authors found no evidence for \ce{C-D} bond cleavage producing \ce{CD2OH + D}. The quantum-dynamics calculations were consistent with Satyapal's results, reporting an 82\% yield of \ce{CH3O + H}, while also concluding (as Satyapal did not) that \ce{C-O} cleavage forms \ce{CH3 + OH} products with an 18\% yield.\cite{cigrang_modeling_2024} Finally, in a very different experimental approach, rotational spectroscopy enabled direct isomer-specific detection of both \ce{CH3O} and \ce{CH2OH}, along with \ce{H2CO}, following 193~nm photolysis.\cite{widicus_weaver_laboratory_2017} Tentative branching fractions from these measurements favored \ce{CH2OH} over \ce{CH3O} and suggested a small, though measurable ($\sim2$ \%), contribution from \ce{H2CO}. To date, a unified approach that combines universal detection with sufficient time resolution to observe primary photoproducts has not been employed for this system following 193-nm excitation. These challenges are not unique to methanol, but methanol provides a compelling and tractable case study in which competing reaction pathways, isomeric products, and pressure-dependent effects converge.

A central challenge in establishing photodissociation branching is distinguishing products formed directly in the initial photofragmentation event from those generated by subsequent photochemical or collisional processes. Resolving this distinction in a collisional environment requires both species-specific detection and sufficient temporal resolution to determine whether an observed product is formed promptly or evolves through the subsequent reaction network. Synchrotron-based photoionization (PI) mass spectrometry has significantly advanced this field by enabling tunable, isomer-sensitive detection of neutral species with high temporal resolution.\cite{antonov_boldly_2019, taatjes_2008_imaging} Complete mass spectra are obtained as a function of reaction time, providing quantitative concentration--time profiles for neutrals with known photoionization cross sections or relative time-dependent signals for those without. Time-resolved photoelectron--photoion coincidence (TR-PEPICO) spectroscopy\cite{rosch_high-resolution_2022,rosch_so2_2023,rosch_high-resolution_2026} offers additional valuable observables: mass-selected photoelectron spectra (ms-PES) provide more detailed chemically specific fingerprints in multi-species reactive systems that help disentangle isomeric contributions, while coincidence detection affords fast instrumental time response, improving direct assessment of early-time formation dynamics. 

Another challenge specific to experiments of methanol photodissociation is the difficulty of detecting the methoxy radical by photoionization. Although H atoms have been observed as a major product from the dominant \ce{O-H} bond dissociation channel, its cofragment radical, methoxy, has not been directly observed by photoionization. Wen \textit{et al.} measured center-of-mass translational energy distributions by detecting Rydberg-tagged H atoms.  Because they detect an atomic species, the internal energy distribution of the cofragment radical is reflected in their structured translational energy distribution, which they assigned to a progression of the \ce{O-CH3} stretching mode of methoxy radical.\cite{wen_photodissociation_1994} Previous efforts to directly observe the methoxy radical following methanol photodissociation, using either photoionization or electron impact ionization, were unsuccessful,\cite{lee_distributions_2004} which was attributed by the authors to the instability of methoxy in its cationic state. We address this challenge in the present study by using slightly above-threshold ionization to detect the methoxy radical directly, obtaining a photoelectron spectrum that shows clear evidence of \ce{CH3O+}, the methoxy cation. 

\begin{figure}[!h]
    \centering
    \includegraphics[width=\columnwidth]{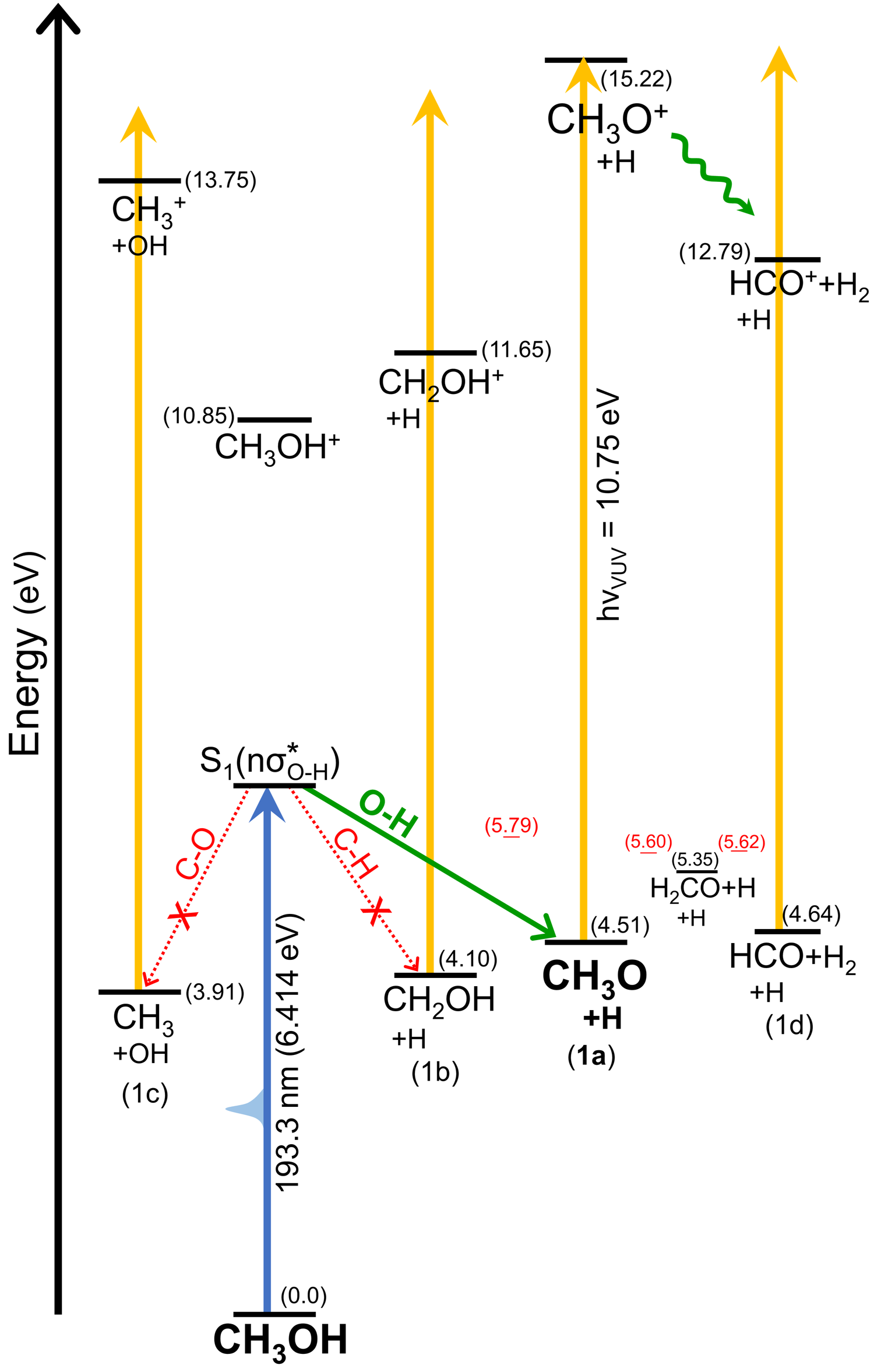}
    \caption{Energetically available pathways in the 193-nm photolysis of methanol, along with VUV detection schemes. Energy levels in units of eV relative to \ce{CH3OH} (in black parentheses) are based on Active Thermochemical Tables,\cite{ruscic_active_2015,ATcT_1.222} whereas saddle point energies (in red) are taken from CCSD(T) values by Xu \textit{et al}.\cite{xu_2015} }
    \label{fig:energydiagram}
\end{figure}

The initial photoproduct channels energetically accessible at 193 nm (6.42 eV, \SI{620}{\kilo\joule\per\mole}) are summarized in Eqs.~\ref{eq:MeO}--\ref{eq:carbene}, with selected channels illustrated in Figure~\ref{fig:energydiagram}. Each channel is listed in Eqs.~\ref{eq:MeO}--\ref{eq:carbene} with its corresponding enthalpy change (\SI{}{\kilo\joule\per\mole}), evaluated using 0 K enthalpies of formation from the Active Thermochemical Tables.\cite{ruscic_active_2015} These channels span a wide range of chemical outcomes, from simple bond cleavage to rearrangement pathways leading to transient species such as hydroxymethylene (HCOH), which we have previously detected and kinetically characterized following 193-nm photolysis of methanol by multiplexed photoionization mass spectrometry in the gas phase.\cite{hockey_direct_2024} Importantly, many of the products formed directly or indirectly following photofragmentation participate in fast radical--radical and radical--molecule reactions on millisecond timescales, making it essential to interpret observed kinetics in the context of a coupled reaction network rather than as isolated formation events.\cite{jasper_kinetics_2007} 
\begingroup
\makeatletter
\renewcommand{\tagform@}[1]{#1}
\makeatother
\begin{subequations} \label{eq:photodissociation}
\begin{align}
        \ce{CH3OH} & \rightarrow \MeO + \ce{H} & &+435.0 \: \SI{}{\kilo\joule\per\mole} \label{eq:MeO} \\
        & \rightarrow \HM +\ce{H} & &+395.9 \label{eq:HM} \\
        & \rightarrow \methyl + \ce{OH} & &+377.1 \label{eq:methyl} \\
        & \rightarrow \HCO + \ce{H2} + \ce{H} & &+447.4 \label{eq:HCO} \\
        & \rightarrow \ce{^3CH2} + \water & &+342.1 \label{eq:methylene} \\
        & \rightarrow \form + \ce{H2} & &+84.6  \label{eq:formaldehyde} \\
        & \rightarrow \carbene + \ce{H2} & &+302.7 \label{eq:carbene} 
\end{align}
\end{subequations}
\endgroup

To this end, we employ kinetic modeling to assess consistency between observed time-dependent behavior and plausible chemical mechanisms. By comparing species-specific TR-PEPICO kinetic data with simulated reaction-flux analysis, we identify which features of the data are consistent with prompt primary formation, which must arise from secondary chemistry, and where existing mechanisms are incomplete or insufficient. This network-level perspective is particularly relevant for complex hydrocarbon and radical systems, where apparent discrepancies in primary photolytic branching fractions often reflect complicated interconnected reaction networks and insufficient experimental time resolution rather than fundamental disagreements about primary chemistry.

By emphasizing multiplexed constraints, this work provides new insight into methanol photochemistry under collisional conditions and highlights both the power and the limitations of current approaches to reaction-network analysis. More broadly, it underscores the importance of combining complementary experimental observables with kinetic reasoning when confronting chemically rich systems. In the following sections, we describe the experimental methods used to obtain time-resolved, chemically specific measurements of methanol photochemistry using TR-PEPICO, followed by the kinetic modeling framework employed to interpret the observed temporal behavior across multiple species and conditions.

\section{Methods} \label{sec:methods}

\subsection{Time-resolved PEPICO} \label{subsec:PEPICO}

A detailed description of the time-resolved high-resolution PEPICO instrument is provided elsewhere;\cite{rosch_high-resolution_2022,rosch_so2_2023,rosch_high-resolution_2026} only key features are summarized here. Laser pulses from an ArF excimer laser (Compex 110, Coherent, 15 ns pulse width, 193 nm, 10 Hz repetition rate) propagated down the main axis of a  10.5-mm-diameter flow reactor tube that has a 200-$\mu$m-diameter pinhole in its sidewall. The inner surface of the reactor is coated with halocarbon wax, and encloses a continuous flow of reactant \ce{CH3OH} (Sigma Aldrich, $\geq 99.9$ \%) diluted in helium at a well-defined mole fraction and pressure. The methanol mole fraction was varied from 0.0086 to 0.45 \% at a total pressure of 10 Torr, leading to number densities of \num{2.79e13} to \num{1.47e15} \mcc. The flow rate was controlled so that every laser pulse excites a fresh sample of reactant molecules. Reactant, intermediate, and product molecules continuously expanded through the pinhole, forming a molecular beam that is crossed by vacuum-ultraviolet (VUV) radiation 21 mm after the expansion orifice. Quasi-continuous VUV radiation from the Chemical Dynamics Beamline (9.0.2) of the Advanced Light Source synchrotron was utilized for this experiment, and the intensity was monitored using a photodiode (SXUV-100, Optodiode) on the exit side. 

Upon ionization, an $e^-$/ion pair is generated from each neutral at the center of the 48-electrode system.  The charged particles are accelerated in opposite directions and detected on separate time- and position-sensitive delay-line microchannel plate detectors (HEX75, RoentDek). The time and position of each $e^-$ and ion impact is continuously recorded in a multi-start multi-stop approach, and all the $e^-$/ion pairs are registered as `coincidences' where the time difference between them ($\Delta t_\mathrm{ion-e^-}$) is considered as the ion time-of-flight (ToF), yielding the $m/z$ ratio of the detected ion.\cite{rosch_high-resolution_2026} The multiplexed nature of the TR-PEPICO measurement originates from recording $\Delta t_\mathrm{ion-e^-}$ (the ToF mass axis), $\Delta t_\mathrm{laser-e^-}$ (kinetic time axis), and ($x, y$) impact positions on the $e^-$/ion detectors, along with the tunable photon energy ($h\nu_{\text{VUV}}$) axis for each coincidence. High mass resolution $m/\Delta m$ ranging between 5400 and 6300 was achieved in this experiment (see Figure S1 in Supporting Information, SI), enabling definitive assignment of each species' molecular formula using their exact cationic masses.\cite{ame2012,codata2022} Both ToF-broadening and cation recoil measurements provide clear distinction between parent ions and daughter ions formed by dissociative ionization.   We assign and distinguish isomers via mass-selected photoelectron spectra (ms-PES), where the velocity map imaging (VMI) radius-to-electron kinetic energy (eKE) conversion was calibrated using Xe at $h\nu_{\text{VUV}}$ ranging from 12.13 to 15.13 eV and the VMI reconstruction was processed using the MELEXIR algorithm.\cite{dick_melexir_2019} A transit-time correction method\cite{rosch_high-resolution_2026} provided an 8.4 $\pm$ 1.3 $\mu$s time response in this experiment (see Figure S2), which is sufficient to distinguish whether a species is generated from a direct primary photodissociation event or produced from bimolecular reactions in a collisional environment. We employed a careful choice of ion detector region-of-interest in order to include only the information from the molecular beam of the gas expansion and to reject the contributions from background molecules in the vacuum chamber. The average false coincidence background was removed from all of the presented kinetic time traces.

\subsection{Kinetic Observation and Modeling} \label{subsec:kinetics}

In these experiments species assignments at each nominal \mz{} were made using their photoelectron spectral signatures. The species emphasized in this work---\MeOH, \methylene, \methyl, \HCO, \form, \HM, \MeO, \ce{CH3OCH3}, \ce{CH3OOCH3}---were monitored at their parent \mz{}. Table \ref{tab:detected} summarizes the detected species, observed \mz{}, and literature ionization energies (IE) used to guide selection of VUV photon energies for assignments and interference suppression. 

\begin{table}[htb!]
\centering
\caption{Major detected species in experiments. }
\label{tab:detected}
\begin{tabular}{l l l l}
\hline
\hline
  & \mz & IE (eV) & \\
\hline
\ce{^3CH2}   & 14.015 & 10.3864 & \cite{willitsch_ionization_2002} \\
\ce{CH3}   & 15.023 & 9.839   & \cite{schulenburg_rovibrational_2006} \\
\ce{HCO}   & 29.002 &  8.15022   & \cite{mayer_doubleresonance_1995} \\
\ce{H2CO}  & 30.010 & 10.889  & \cite{niu_high_1993} \\
\ce{CH2OH} & 31.018 & 7.56 & \cite{baker_1995}\\ 
\ce{CH3O}  & 31.018 & 10.701   &  \cite{tang_threshold_2020} \\
\MeOH      & 32.026 & 10.846  & \cite{macneil_high-resolution_1977} \\
\ce{CH3OCH3}      & 46.041 & 10.025  & \cite{butler_1984} \\
\ce{CH3OOCH3}      & 62.036 & 9.71  & \cite{kimura_1975} \\
\hline
\end{tabular}
\end{table}
In addition to direct primary photoproduct formation, secondary chemistry occurs on the millisecond timescale under the bath-gas and pressure conditions of these experiments. To interpret the observed kinetics and to connect signals across multiple species and conditions, we constructed a comprehensive kinetic model using the Kintecus software package.\cite{ianni_comparison_2003} The model was used to simulate coupled time-dependent concentration profiles and to test whether a single, internally consistent chemical mechanism can reproduce the ensemble of observed behaviors (prompt rises, decays, and delayed growth). In this framework, experimentally obtained time-dependent concentration traces provide quantitative constraints for selected species using literature photoionization cross sections, while relative traces for those species with unknown cross sections provide additional constraints on temporal evolution and reactivity. The model is therefore used to distinguish prompt primary production from delayed production followed by consumption and assess the sensitivity of observed kinetics to key reactions.

The model was constructed from reactions with rate coefficients obtained from the literature, including experimental measurements, evaluated kinetic databases, and theoretical calculations. Table \ref{tab:mechanism} lists a subset of reactions identified by sensitivity analysis as most influential for the observed kinetics over the experimental time window. The complete reaction set and rate coefficients are provided in the SI (Section S2), including additional literature sources used for reactions that make only minor contributions under the present conditions.\cite{li_experimental_1996,harding_orxns_2005,failes_rate_1982,lefevre_kinetics_1972,gamez_competitive_2019,stoeckel_time-resolved_1985,laufer_kinetics_1981} Where reliable rate coefficients were unavailable, estimates were adopted as described in Table \ref{tab:mechanism} and the SI. Rate coefficients were not adjusted to optimize agreement with the experimental data. Instead, the model predictions were determined by the listed reactions and their associated rate coefficients, together with the initial concentrations of primary photoproducts used to initialize the simulations. 

\begin{table*}[!t]
\centering

\caption{Subset of the most important reactions used to simulate the
time-dependent concentration profiles, with rate coefficients at 298 K
and 10 Torr. The full model is available in the SI,
Section~S2. }
\label{tab:mechanism}

\begin{threeparttable}

\small
\setlength{\tabcolsep}{3pt}

\begin{tabular}{@{} c l c l @{}}
\hline
\hline
Rxn. &  & {\shortstack{$k_{298\,\mathrm{K}}$\\(\rate{})}} & Reference \\
\hline

\rxnlabel{rxn:MeOH-OH-HM} 
    & \ce{CH3OH + OH -> CH2OH + H2O} %
    & \num{7.75e-13} %
    & \cite{burkholder_chemical_2019} \\

\rxnlabel{rxn:MeOH-OH-MeO} 
    & \ce{CH3OH + OH -> CH3O + H2O} %
    & \num{1.37e-13} %
    & \cite{burkholder_chemical_2019} \\

\rxnlabel{rxn:MeO-H-methyl} 
    & \ce{CH3O + H -> CH3 + OH} %
    & \num{1.59e-10} %
    & \tnote{a} \\

\rxnlabel{rxn:MeO-H-form} 
    & \ce{CH3O + H -> H2CO + H2} %
    & \num{5.16e-11} %
    & \tnote{b} \\

\rxnlabel{rxn:MeO-H-methylene} 
    & \ce{CH3O + H -> ^1CH2 + H2O} %
    & \num{1.21e-11} %
    & \tnote{a} \\

\rxnlabel{rxn:MeO-H-HM} 
    & \ce{CH3O + H -> CH2OH + H} %
    & \num{7.85e-12} %
    & \tnote{a} \\

\rxnlabel{rxn:MeO-H-HCOH} 
    & \ce{CH3O + H -> HCOH + H2} %
    & \num{3.05e-12} %
    & \tnote{a} \\

\rxnlabel{rxn:MeO-MeO-peroxide} 
    & \ce{CH3O + CH3O -> CH3OOCH3} %
    & \num{4.4e-12} %
    & \tnote{c} \\

\rxnlabel{rxn:MeO-methyl-form} 
    & \ce{CH3O + CH3 -> H2CO + CH4} %
    & \num{2e-11} %
    & \tnote{d} \\

\rxnlabel{rxn:MeO-methyl-eth} 
    & \ce{CH3O + CH3 -> CH3OCH3} %
    & \num{4e-11} %
    & \tnote{d} \\

\rxnlabel{rxn:MeO-HM-form} 
    & \ce{CH3O + CH2OH -> CH3OH + H2CO} %
    & \num{4e-11} %
    & \cite{tsang_chemical_1987} \\

\rxnlabel{rxn:MeO-OH-form} 
    & \ce{CH3O + OH -> H2CO + H2O} %
    & \num{3e-11} %
    & \cite{tsang_chemical_1986} \\

\rxnlabel{rxn:HM-H-methyl} 
    & \ce{CH2OH + H -> CH3 + OH} %
    & \num{1.6e-10} %
    & \cite{tsang_chemical_1987}\\

\rxnlabel{rxn:HM-H-form} 
    & \ce{CH2OH + H -> H2CO + H2} %
    & \num{1e-12} %
    & \tnote{e} \\

\rxnlabel{rxn:HM-HM-peroxide} 
    & \ce{CH2OH + CH2OH -> HOCH2CH2OH} %
    & \num{1e-11} %
    & \cite{tsang_chemical_1987} \\

\rxnlabel{rxn:HM-methyl-EtOH} 
    & \ce{CH2OH + CH3 -> C2H5OH} %
    & \num{8.7e-11} %
    & \cite{sivaramakrishnan_rate_2010} \\

\rxnlabel{rxn:HM-OH-form} 
    & \ce{CH2OH + OH -> H2CO + H2O} %
    & \num{4e-11} %
    & \cite{tsang_chemical_1987} \\

\rxnlabel{rxn:HM-HCO-form} 
    & \ce{CH2OH + HCO -> H2CO + H2CO} %
    & \num{3e-10} %
    & \cite{tsang_chemical_1987} \\

\rxnlabel{rxn:methyl-H-MeH} 
    & \ce{CH3 + H -> CH4} %
    & \num{1.5e-11} %
    & \tnote{f} \\

\rxnlabel{rxn:methyl-methyl-Et} 
    & \ce{CH3 + CH3 -> C2H6} %
    & \num{4.6e-11} %
    & \cite{wang_direct_2001} \\

\rxnlabel{rxn:methyl-OH-methylene} 
    & \ce{CH3 + OH -> ^3CH2 + H2O} %
    & \num{2.25e-11} %
    & \cite{jasper_kinetics_2007} \\

\rxnlabel{rxn:methyl-OH-MeOH} 
    & \ce{CH3 + OH -> CH3OH} %
    & \num{2.25e-11} %
    & \cite{jasper_kinetics_2007} \\

\rxnlabel{rxn:methyl-HCO} 
    & \ce{CH3 + HCO -> CH4 + CO} %
    & \num{2e-10} %
    & \cite{tsang_chemical_1986} \\

\rxnlabel{rxn:methyl-methylene-Ety} 
    & \ce{CH3 + ^3CH2 -> C2H4 + H} %
    & \num{2.1e-10} %
    & \cite{wang_direct_2001} \\

\rxnlabel{rxn:methylene-He} 
    & \ce{^1CH2 + He -> ^3CH2 + He} %
    & \num{3.2e-12} %
    & \cite{bley_ch2_1993} \\

\rxnlabel{rxn:methylene-H} 
    & \ce{^3CH2 + H -> H2 + CH} %
    & \num{2e-10} %
    & \cite{baulch_evaluated_1992} \\

\rxnlabel{rxn:form-OH-HCO} 
    & \ce{OH + H2CO -> HCO + H2O } %
    & \num{8.5e-12} %
    & \cite{burkholder_chemical_2019} \\

\rxnlabel{rxn:HCO-H-HH} 
    & \ce{HCO + H -> H2 + CO} %
    & \num{1.5e-10} %
    & \cite{baulch_evaluated_1992} \\

\rxnlabel{rxn:CH-H2O-form} 
    & \ce{CH + H2O -> H2CO + H} %
    & \num{3.05e-11} %
    & \cite{manion_nist_2015} \\

\rxnlabel{rxn:CH-Et-methyl} 
    & \ce{CH + C2H6 -> C2H4 + CH3} %
    & \num{1.3e-10} %
    & \cite{manion_nist_2015} \\

\hline
\end{tabular}
\begin{tablenotes}[flushleft]
\footnotesize
\item[a] Unpublished calculations by A. W. Jasper using the master equation from Ref. \cite{jasper_kinetics_2007}.
\item[b] Estimated by R. Sivaramakrishnan by analogy to calculated radical--radical H-atom abstraction kinetics from Wu et al.\cite{wu_radicalradical_2020}
\item[c] Room-temperature capture-rate estimate by R. Sivaramakrishnan for radical--radical association.
\item[d] Based on theoretical calculations for the \ce{CH3 + CH3O} reaction reported by Sivaramakrishnan et al.,\cite{sivaramakrishnan_roaming_2011} the total rate coefficient was retained from the original estimate, with the branching adjusted to favor association over H-atom abstraction.
\item[e] Estimated by R. Sivaramakrishnan based on mechanistic considerations and analogous radical--radical H-atom abstraction kinetics at 300 K; the value was chosen to represent a minor contribution from the direct-abstraction channel.
\item[f] Rate coefficient at 298 K and 10 Torr obtained from the unpublished theory-based pressure-dependent fit incorporated into the ThInK mechanism.\cite{klippenstein_theoretically_2025}
\end{tablenotes}
\end{threeparttable}
\end{table*}

\subsection{Reaction Flux Analysis}

In addition to simulating time-dependent species concentrations (\mcc{}), reaction fluxes (\flux{}) were extracted from the kinetic model to provide mechanistic insight into the dominant formation and loss pathways for key products. Reaction fluxes quantify the instantaneous rate at which a given reaction contributes to the production, consumption, and net change per unit time, i.e., the sum of production and consumption. 

All flux calculations were performed using the built-in reaction rate output functionality of Kintecus. For a given reaction $j$, 
\begin{equation}
    \text{Flux}_j(t) = k_j\prod_i [\ce{X}_i](t)
    \mainequation
    \label{eq:flux}
\end{equation}
where $k_j$ is the rate coefficient and $[\ce{X}_i](t)$ is the time-dependent concentration of reactant species $i$ for that reaction. For each species of interest, total production and consumption fluxes were obtained by summing the fluxes of all reactions that produce or consume that species, respectively. The importance of each reaction $j$ was evaluated by summing over $\text{Flux}_j(t)$ from $t=0$ to 10 ms in the simulation.

Because photodissociation is not implemented explicitly as a reaction in the model, photoproduct formation is represented by nonzero initial concentrations assigned to each photoproduct at $t=0$ ms, because the sub-ps photodissociation\cite{wen_photodissociation_1994} would occur instantaneously relative to our 8-$\mu$s response time. These initial concentrations reflect assumed photodissociation channel distributions and are used to seed the subsequent chemical evolution. Comparison of the simulated and experimental concentration profiles was then used to evaluate whether the assumed initial photoproduct distributions could reproduce the observed kinetics. Reaction fluxes were evaluated under representative experimental conditions (10 Torr He bath gas) and at methanol concentrations corresponding to the experiments.

\section{Results} \label{sec:results}

\subsection{Photoproduct Assignment from Photoelectron Spectroscopy}
\label{subsec:identification}

\begin{figure}[h!]
    \centering
    \includegraphics[width=3.25in]{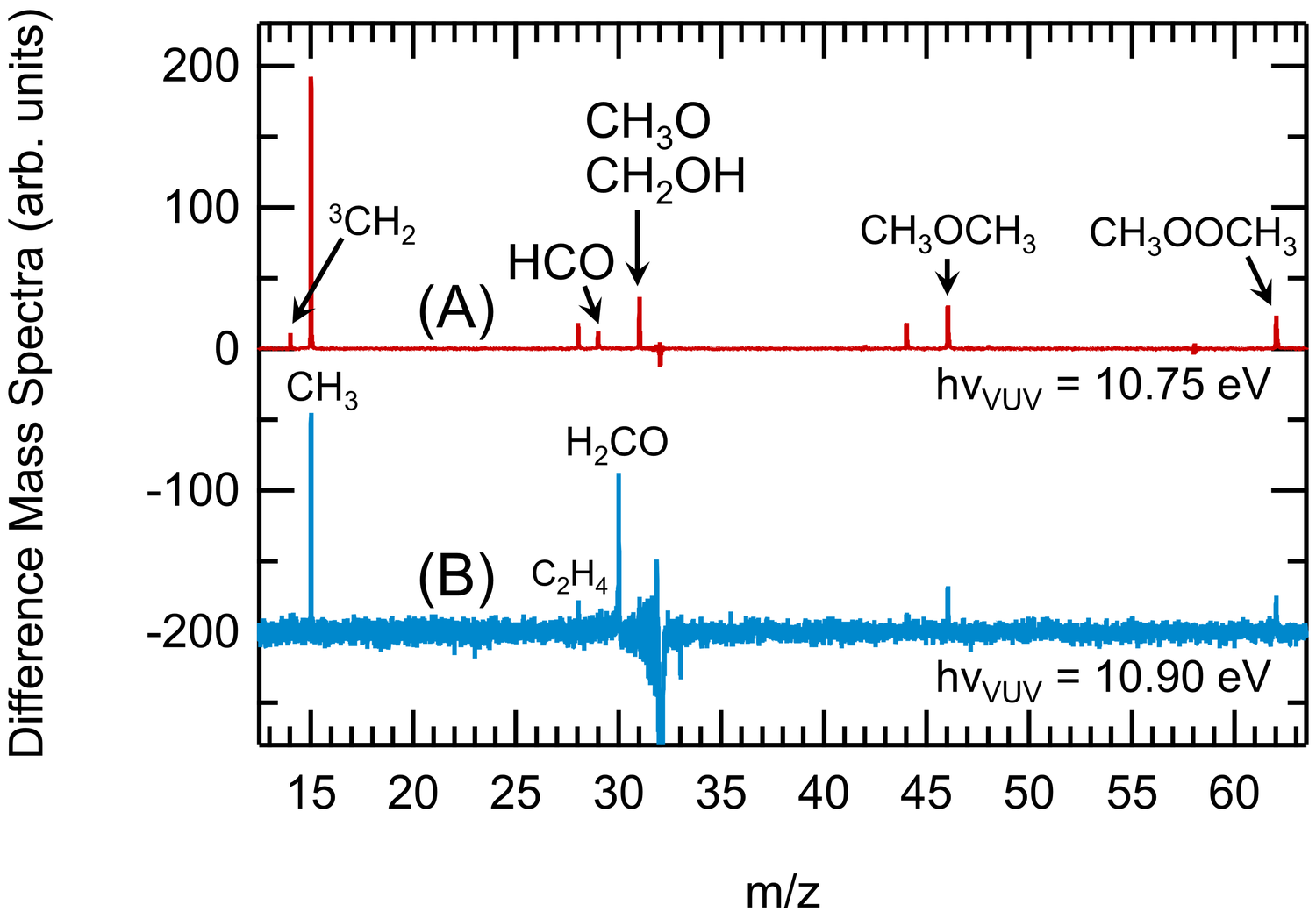}
    \caption{Difference mass spectra taken upon 193-nm excitation of \MeOH{}, integrated over the first 10 ms ($P$ = 10 Torr, [\MeOH{}] = \SI{3.66E14}{\molecule\per\centi\meter\cubed}). (A) With the probing photon energy of $h\nu_{\mathrm{VUV}}$ = 10.75 eV where \MeOH{} photoionization is minimized, product mass peaks at \mz{} = 14, 15, 28, 29, 31, 44, 46, and 62 are observed. (B) Using $h\nu_{\mathrm{VUV}}$ = 10.90 eV, methanol is ionized, limiting instrumental dynamic range due to its intense signal at \mz{} 32 that appears with a negative amplitude. An additional product at \mz{} 30 is observed along with other relatively strong peaks such as \mz{} 15, 46, and 62. }
    \label{fig:PEPICO-MS}
\end{figure}

The difference mass spectra (pre-photolysis subtracted from post-photolysis) obtained within 10 ms of the UV laser pulse show formation of several products. The difference spectra obtained at $h\nu_{\mathrm{VUV}}$ = 10.75 and 10.90 eV are shown in Figure~\ref{fig:PEPICO-MS}, with positive features denoting production and negative features consumption. The dip at \mz{} 32 corresponds to the fractional depletion of methanol upon photolysis, where we see comparable depletion (1.66 $\pm$ 0.25 \% with $F_{193}=43.1 \text{ mJ cm}^{-2}$, see Figure S3) versus absorbed fraction estimated from the absorption cross section $3.1\times10^{-19}$ cm$^{2}$ at 193 nm ($\times 4.2\times10^{16} \text{ photons cm}^{-2}=1.30$ \%).\cite{cheng_absorption_2002} Significant peaks are observed at \mz{} = 14.015 (\ce{CH2}), 15.023 (\ce{CH3}), 28.031 (\ce{C2H4}), 29.002 (\ce{CHO}), 31.018 (\ce{CH3O}), 44.026 (\ce{C2H4O}), 46.041 (\ce{C2H6O}), and 62.036 (\ce{C2H6O2}), which could represent primary photoproducts or secondary reaction products that form more slowly under these reactive conditions. Given the high mass resolution of the TR-PEPICO instrument (see Figure S1), the observed $m/z$ is sufficient to unambiguously define the molecular formula shown above. 

\begin{figure*}[!t]
    \centering
    \includegraphics[width=0.8\textwidth]{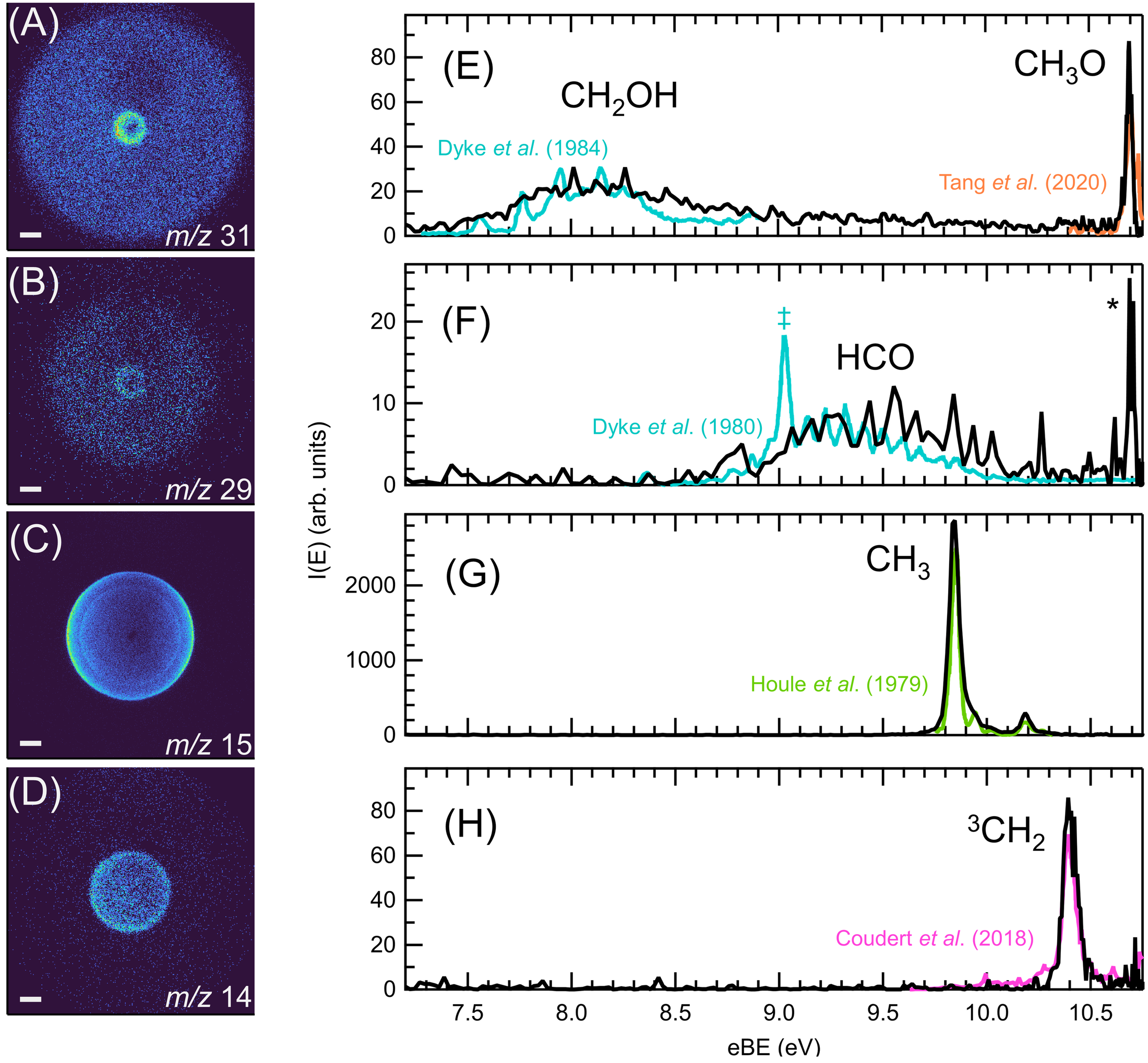}
    \caption{(Left, (A)--(D)) Photoelectron images corresponding to \mz{} 31, 29, 15, and 14 measured with $h\nu_{\mathrm{VUV}}$ = 10.75 eV. Scale bars represent 5 mm in the detector dimension. (Right, (E)--(H)) Dispersive photoelectron spectra (black) vs eBE (eBE = $h\nu_{\mathrm{VUV}}-\mathrm{eKE}$), derived from the velocity-mapped photoelectron images on the left. Isomer assignments for each species are made by comparison with overlaid literature PESs (colored).\cite{dyke_observation_1984,tang_threshold_2020,dyke_first_1980,houle_photoelectron_1979,coudert_experimental_2018} In (F), a band labeled with $\ddag$ was previously assigned as the He I $\beta$ band of formaldehyde.\cite{dyke_first_1980} The asterisk-labeled band represents cationic fragmentation from $\MeO^{+}$. The reference spectrum of \ce{^3CH2} in (H) was blue-shifted by +10 meV. } 
    \label{fig:PES-major}
\end{figure*}

The structural identity of each product can be identified based on its ms-PES. We begin by identifying some of the most prominent product peaks that appear in the mass spectrum: \mz{} 14, 15, 29, and 31. Figure~\ref{fig:PES-major} presents the photoelectron images (left) and corresponding dispersive photoelectron spectra (right) of these species following methanol photodissociation at 193 nm measured with $h\nu_{\mathrm{VUV}}$ = 10.75 eV. The most interesting observation can be seen from \mz{} 31 (Figure \ref{fig:PES-major}A), where we observe two distinct photoelectron distributions: an inner, single photoelectron ring with small eKE of 0.05 eV (electron binding energy (eBE) = 10.70 eV), and an outer photoelectron ring with larger eKE in a broad distribution (eBE ranging 7.5 to 8.8 eV). Comparing these photoelectron spectral signatures with the previously reported PESs (Figure \ref{fig:PES-major}E),\cite{tang_threshold_2020,dyke_observation_1984} the two distinct distributions can be confidently assigned to the structural isomers of methoxy (\ce{CH3O}) and hydroxymethyl (\ce{CH2OH}) radicals, respectively. The shapes of the photoelectron spectra clearly show that \HM{} undergoes a large geometry change upon ionization, whereas the cation of \ce{CH3O+} has a  geometry similar to neutral \MeO{}. Our \mz{} 31 ms-PES clearly confirms the co-existence of both isomers following 193-nm photolysis of methanol. Note that the choice of $h\nu_{\mathrm{VUV}}$ is critical to our ability to observe the methoxy radical. The photon energy must be above the adiabatic ionization energy (AIE) of methoxy, which is 10.701 $\pm$ 0.005 eV.\cite{tang_threshold_2020} However, at the slightly higher photon energy of 10.90 eV, the false coincidence background from the ionization of \ce{CH3OH} (AIE =  10.846 eV)\cite{macneil_high-resolution_1977} obscures small intensity peaks (such as \mz{} 14, 29, and 31) as shown in Figure \ref{fig:PEPICO-MS}B. Hence, in this system methoxy may be observed only over a fairly narrow range of $h\nu_{\mathrm{VUV}}$, which can be achieved due to the continuously tunable synchrotron VUV radiation source.  

We assign the \mz{} 29, 15, and 14 species as formyl radical (\ce{HCO}), methyl radical (\ce{CH3}), and triplet methylene (\ce{^3CH2}), respectively, based on the agreement with the literature PESs\cite{dyke_first_1980,houle_photoelectron_1979,coudert_experimental_2018} (Figure \ref{fig:PES-major}F--H). Whereas the broad eBE distribution in Figure \ref{fig:PES-major}F ranging from 8.8 to 10.1 eV at \mz{} 29 represents the formyl radical, the asterisk-labeled band is inconsistent with the photoelectron spectrum expected for parent ionization of the formyl radical but is energetically identical to the photoelectrons from \ce{CH3O}. This identical energy, together with the kinetic energy release we observe in some of the \mz{} 29 cations, is evidence of dissociative ionization of methoxy radical, yielding a \mz{} 29 daughter ion even at this near-threshold photon energy. Our ability to cleanly disentangle daughter ions from parent ions in the photoionization of neutral molecules is one of the key advantages of our PEPICO instrument. We will present a complete analysis of the dissociative ionization of the methoxy radical in a future publication.  The photoelectron images of \mz{} 15 and 14 show a dominant single photoelectron ring with eBEs of 9.84 and 10.40, respectively (Figure \ref{fig:PES-major}G, H), in agreement with literature spectra of \ce{CH3} and \ce{^3CH2}.\cite{houle_photoelectron_1979,coudert_experimental_2018} PE images and spectra of C2 species are shown in the SI (Figure S4), which are supported by comparison with literature photoelectron spectra. The ms-PES of \mz{} 46 and 62 clearly identify these species as dimethyl ether (\ce{CH3OCH3})\cite{butler_1984} and dimethyl peroxide (\ce{CH3OOCH3}),\cite{kimura_1975} respectively. \mz{} 28 is identified as ethylene (\ce{C2H4}).\cite{carlier_1979} At \mz{} 44, we observe two isomers of \ce{C2H4O}:  vinyl alcohol (\ce{CH2CHOH})\cite{matti_1989} and acetaldehyde (\ce{CH3CHO}).\cite{yencha_2013} Regarding \mz{} 30, we identify formaldehyde (\ce{H2CO}) based on the agreement with its reported IE and PES\cite{niu_high_1993} (Figure S5), which is consistent with the strong appearance in the difference mass spectrum at $h\nu_{\mathrm{VUV}}$ = 10.90 eV (Figure \ref{fig:PEPICO-MS}). A strong formaldehyde signal at its ionization threshold is consistent with our previously published work\cite{hockey_direct_2024} using multiplexed photoionization mass spectrometry (MPIMS), where the observation of high-energy isomer hydroxymethylene (\ce{HCOH}) was the focus. We note that in the present TR-PEPICO experiments we did not detect HCOH at \mz{} 30. This discrepancy is currently being investigated.   

\subsection{Time-Resolved Product Formation Observed by PEPICO}
\label{subsec:results-pepico}

\begin{figure} [h!]
    \centering
    \includegraphics[width=3.25in]{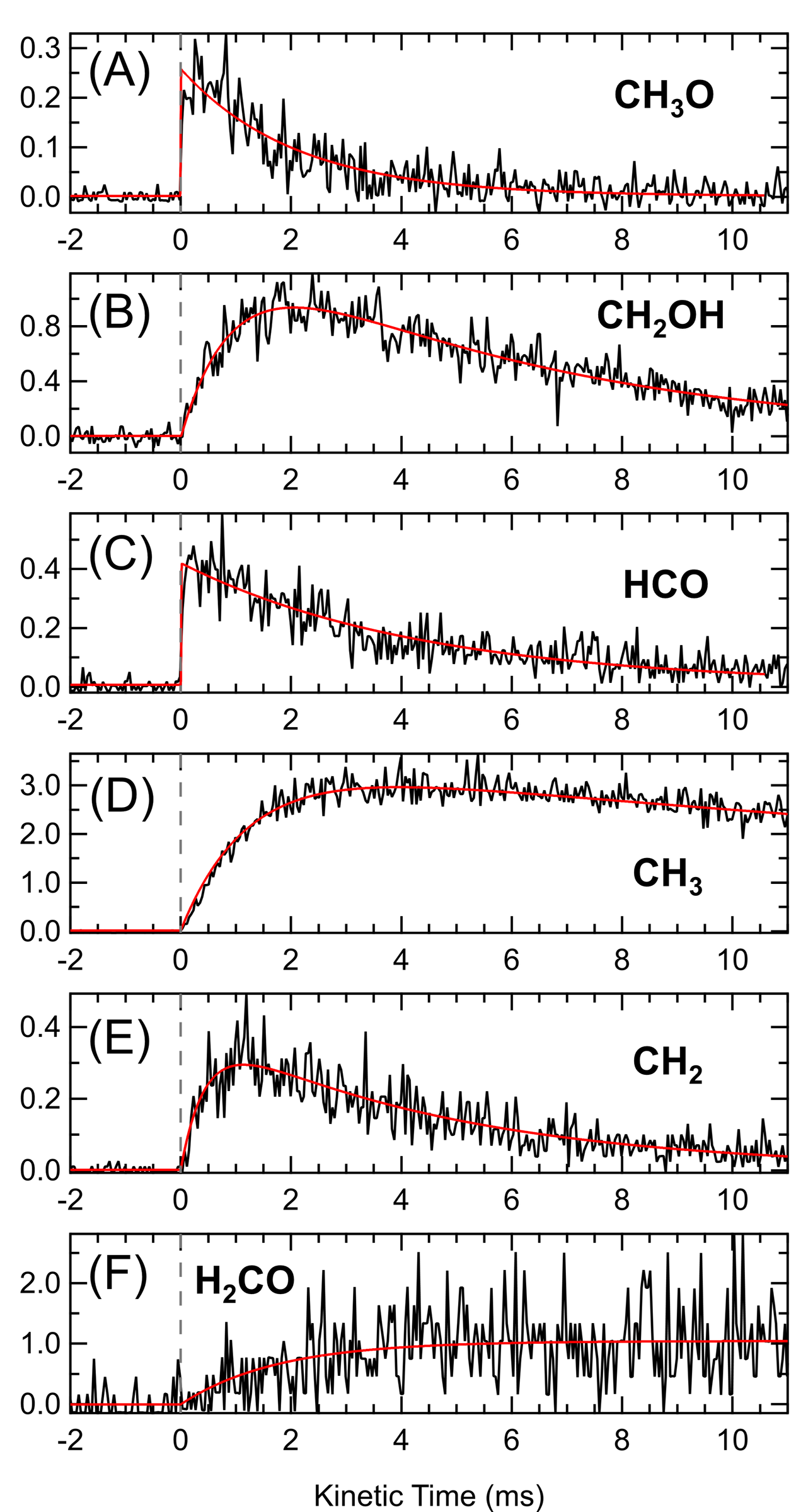}
    \caption{Kinetic time traces of key species taken upon 193 nm photoexcitation of \MeOH{} measured with $h\nu_{\mathrm{VUV}}$ = 10.75 eV for panels (A)--(E) (black, bin size = 40 $\mu$s), plotted along with the fitted curves of Gaussian-convolved exponential functions (red, see SI section S1.9 for details). For \mz{} 31, temporal information of two isomers of (A) \MeO{} and (B) \HM{} were separately extracted and analyzed by utilizing region-of-interest coincidence filters on the e$^{-}$ detector.  For (C) \mz{} 29, near-center photoelectrons were excluded to observe neutral \ce{HCO} photoionization only. The kinetic trace of \mz{} 30 in (F) was measured with $h\nu_{\mathrm{VUV}}$ = 10.90 eV. }
    \label{fig:pepico-kinetics}
\end{figure}

Figure~\ref{fig:pepico-kinetics} presents representative kinetic traces for key species observed following 193-nm photolysis of \MeOH{} in helium, measured with $h\nu_{\mathrm{VUV}}$ = 10.75 eV (10.90 eV for \form{}). The data are shown as relative coincidence signals (black lines) and analytical fits to the data (red lines). To isolate the signals due to \ce{CH3O} and \ce{CH2OH}, we utilized a circular region-of-interest (ROI) to select coincidences from specific regions of the electron detector. By retaining only coincidences with small eKE ($r_e < 5$ mm radius on the electron detector) we extract a kinetic time trace dominated by the \ce{CH3O} isomer.  Conversely, we can extract the kinetics of the \ce{CH2OH} isomer, which produces more energetic electrons, by using an annular ROI on the electron detector that completely excludes low eKE electrons from \ce{CH3O}. Because VMI projects the three-dimensional Newton sphere of photoelectrons onto a two-dimensional detector, the signal for $r_e < 5$ mm, while dominated by \ce{CH3O}, is unavoidably contaminated with signal from \ce{CH2OH}. The true, uncontaminated kinetic trace of \ce{CH3O} can be isolated algebraically,
\begin{equation}
    S_{\ce{CH3O}}(t) = S_{r_e\le5}(t)-C \cdot S_{5<r_e\le30}(t)
    \mainequation
    \label{eq:uncontam}
\end{equation}
where $C$ represents the geometric correction coefficient, which we determined to be 0.034 from the projection of isotropic Newton spheres weighted by the bi-Gaussian speed distribution of \ce{CH2OH}. This procedure is analogous to the hot-electron subtraction used in threshold PEPICO,\cite{sztaray_2003,bodi_2014} here applied to kinetic time traces with a coefficient derived from the measured photoelectron distribution. See SI section S1.8 for a detailed description of this approach. Similarly, the absolute amplitude of \ce{CH2OH} kinetics would be underestimated with a simple description of $S_{5<r_e\le30}(t)$. The accurate kinetic signal of \ce{CH2OH} can be expressed as,
\begin{equation}
    S_{\ce{CH2OH}}(t) = (1+C) \cdot S_{5<r_e\le30}(t)
    \mainequation
    \label{eq:HMsep}
\end{equation}
which includes the \ce{CH2OH} signal with $r_e < 5$ mm that is omitted by the annular ROI.  

\begin{table*}[!t]
\centering
\caption{Fitted time constants of first-order exponential rise/decay kinetics of each species.\textsuperscript{a}}
\label{tab:pepico_rise_decay}

\renewcommand{\arraystretch}{1.15}

\begin{tabularx}{\linewidth}{c l c c >{\raggedright\arraybackslash}X}
\toprule
$\mz$ &
Species &
$\tau_{\mathrm{rise}}$ (ms) &
$\tau_{\mathrm{decay}}$ (ms) &
Fitted amplitude (\mcc) \\
\midrule
14.02 & \ce{CH2}      & $0.44 \pm 0.03$ & $4.55 \pm 0.14$ &
$\num{5.00e11}/\sigma_{\ce{CH2},10.75}$ \\

15.02 & \ce{CH3}      & $1.20 \pm 0.02$ & $28.2 \pm 0.3$ &
$\num{7.42e11}$ \\

28.03 & \ce{C2H4}     & $4.18 \pm 0.15$ & --- &
$\num{1.17e11}$ \\

29.00 & \ce{HCO}      & --- & $4.36 \pm 0.15$ &
$\num{5.14e10}$ \\

30.01 & \ce{H2CO}     & $1.74 \pm 0.29$ & --- &
$\num{5.72e11}$ \\

31.02 & \ce{CH2OH}    & $0.97 \pm 0.04$ & $5.54 \pm 0.14$ &
$\num{1.26e12}/\sigma_{\ce{CH2OH},10.75}$ \\

31.02 & \ce{CH3O}     & --- & $2.08 \pm 0.09$ &
$\num{3.47e11}/\sigma_{\ce{CH3O},10.75}$ \\

44.03 & \ce{CH2CHOH}  & $3.58 \pm 0.17$ & --- &
$\num{5.68e10}$ \\

44.03 & \ce{CH3CHO}   & $5.11 \pm 0.60$ & --- &
$\num{1.91e10}$ \\

46.04 & \ce{CH3OCH3}  & $3.41 \pm 0.09$ & --- &
$\num{1.36e11}$ \\

62.04 & \ce{CH3OOCH3} & $1.34 \pm 0.07$ & --- &
$\num{7.33e11}/\sigma_{\ce{CH3OOCH3},10.75}$ \\

\bottomrule
\end{tabularx}
\raggedright \textsuperscript{a}Fitted peak amplitudes of each species converted to absolute units of molecules cm$^{-3}$ are listed in the rightmost column. Photoionization cross sections are taken from literature wherever possible.\cite{gans_2010,savee_valence_2021,person_1971,cool_2005,zhou_2009,dodson_vuv_2015,cool_2003} For species whose absolute cross sections are unavailable, the concentration amplitude is expressed with respect to $\sigma_{i,10.75}$ in units of Mb. The following conditions were used: [\MeOH] = \SI{3.66e14}{\molecule\per\cubic\centi\meter}, and \SI{35.5}{\milli\joule\per\square\centi\meter} laser fluence. See Tables S1 and S2 for the laser-fluence dependence.
\end{table*}

Figure \ref{fig:pepico-kinetics} shows the extracted time traces of \ce{CH3O} and \ce{CH2OH}. We observe instantaneous formation of \ce{CH3O} (Figure \ref{fig:pepico-kinetics}A), limited only by our temporal instrument response function (IRF, see Figure S2), consistent with the previously reported\cite{wen_photodissociation_1994} prompt cleavage of the \ce{O-H} bond (reaction \ref{eq:MeO}). The fitted exponential decay time constant of \ce{CH3O} is $\tau_\mathrm{decay} = 2.08\pm0.09$ ms under these conditions. Detailed fitting procedures are described in SI (section S1.9 and Eq. S16). In contrast, the time trace of \ce{CH2OH} (Figure \ref{fig:pepico-kinetics}B) shows a striking difference: a slower, non-instantaneous increase with a fitted exponential rise time of $\tau_\mathrm{rise} = 0.97\pm0.04$ ms, followed by signal decay with $\tau_\mathrm{decay} = 5.54\pm0.14$ ms (see Eq. S18). The formation of \ce{CH2OH} therefore occurs on a millisecond timescale, which is evidence that it should not be interpreted as a primary photoproduct from \ce{C-H} bond fission. Instead, it must be produced via bimolecular reactions in the collisional environment. TR-PEPICO  enables us to separate the dramatically different kinetics of methoxy and hydroxymethyl radicals using their distinct photoelectron spectra.

The kinetic time trace of $m/z$ 29, assigned to \ce{HCO}, also has an IRF-limited rise time (Figure \ref{fig:pepico-kinetics}C) with a fitted decay of $\tau_\mathrm{decay} = 4.36 \pm 0.15$ ms. However, unlike all other species, which show a linear increase in amplitude with increasing 193-nm laser fluence, the \ce{HCO} peak amplitude increases non-linearly, showing a photon order of $1.83 \pm 0.07$ (Figure S6), indicating that HCO is formed via a two-photon process. We attribute the photon order slightly less than 2 to minor contamination from the (one-photon dependent) \ce{^{13}C} isotopologue of ethene at \mz{} 29.  Although unimolecular fragmentation of nascent \ce{CH3O -> HCO + H2} is energetically allowed after one-photon photodissociation of \ce{CH3OH}, the translational energy release in the \ce{CH3O + H} product channel measured by Wen et al.\cite{wen_photodissociation_1994} implies the nascent methoxy radical is only modestly excited,  containing 6 to 58 kJ mol$^{-1}$.  Furthermore, the quadratic fluence dependence of HCO rules out this mechanism.  A direct two-photon dissociation of \ce{CH3OH} is also unlikely for the following reason.  Given the unfocused excimer laser beam, with modest fluence of $4\times10^{16} \text{ photons cm}^{-2}$ in a 15-ns pulsewidth, it is highly unlikely that \ce{CH3OH} would absorb a second photon during its short excited state lifetime of $\approx$1 ps.\cite{wen_photodissociation_1994} Instead, the most plausible pathway for prompt HCO formation is the one-photon photodissociation \ce{CH3OH -> CH3O + H}, followed by 193-nm photodissociation of the methoxy radical \ce{CH3O -> HCO + H2} within the 15-ns excimer laser pulsewidth. The relatively cold methoxy radical would be stable for the full 15-ns laser pulse duration, and a one-photon absorption by methoxy would not require a high-fluence laser beam.  

From the kinetic traces of \ce{CH3} and \ce{^3CH2} (Figure \ref{fig:pepico-kinetics}D, E), we observe rise times of $\tau_\mathrm{rise} = 1.20 \pm 0.02$ and $0.44 \pm 0.03$ ms, respectively, which are slower than our IRF. Because \mz{} 15 appears as the most intense peak in the difference mass spectra, one might conclude that \ce{CH3} is a primary photoproduct resulting from \ce{C-O} bond cleavage via reaction (\ref{eq:methyl}). However, Figure \ref{fig:pepico-kinetics}D clearly shows that the methyl radical forms slowly compared to our IRF, and therefore must result from bimolecular chemistry. The kinetic time trace of \ce{^3CH2} shows that it also results from secondary chemistry. Finally the kinetic trace of formaldehyde (\ce{H2CO}) observed at \mz{} 30 is fit by a single exponential with $\tau_\mathrm{rise} = 1.74 \pm 0.29$ ms (Figure~\ref{fig:pepico-kinetics}F), similarly indicating its production via secondary chemistry.  In summary, the only species we detect with an IRF-limited rise time and a one-photon laser-fluence dependence is the methoxy radical, and we assign \ce{CH3O + H} as the only primary photoproduct channel consistent with our data.  Other species arise from either two-photon processes (HCO) or bimolecular chemistry (all other species).

Without reference to our collisional chemical model of the methanol system, the laser fluence and methanol concentration dependence of our experimental time traces provide additional insight to the nature of the bimolecular chemical reactions that ensue after photodissociation of methanol.  Because we photodissociate only a small fraction of \ce{CH3OH} (1.66\% or less), the collisions of primary photoproducts could be expected to be dominated by collisions with He and with \ce{CH3OH}, as they have the largest mole fractions. However, the bimolecular chemistry spawned by the primary photoproducts will be categorized in two classes:  1) minor species (radicals or carbenes, generically denoted X or Y) reacting with \ce{CH3OH} that is in great excess, and 2) reactions between minor species, where both reaction partners have small mole fractions. The first class of reactions should follow pseudo-first-order kinetics, with the rate given by
\begin{equation}
    \mathrm{Rate} = k[\mathrm{X}][\ce{CH3OH}] = k'[\mathrm{X}] = \tau^{-1}[\mathrm{X}]
    \label{eq:radical_CS}
    \mainequation
\end{equation}
where $k' = k[\ce{CH3OH}] = \tau^{-1}$ is the pseudo-first-order rate coefficient that is equal to the reciprocal of the exponential time constant under pseudo-first-order conditions. Hence $k'$ (or $\tau^{-1}$) will be linearly proportional to [\ce{CH3OH}] but independent of the concentration of minor species X, and therefore independent of the laser fluence that creates these minor species.  By contrast, the rate of reactions between minor species X + Y will be
\begin{equation}
    \mathrm{Rate} = k[\mathrm{X}][\mathrm{Y}]
    \label{eq:radical_radical}
    \mainequation
\end{equation}
The concentrations [X] and [Y] will depend on both [\ce{CH3OH}] and the laser fluence that creates the reactive species, and consequently the time constants we observe should depend on laser fluence for the second class of reactions.

By examining the fluence dependence of the time constants listed in Table~\ref{tab:pepico_rise_decay} and SI sections S1.6--S1.7, we gain purely experimental insight to the importance of these two reaction classes. When we decrease the excimer laser fluence with other experimental parameters fixed, the reciprocals of the fitted time constants decrease approximately linearly with decreasing laser fluence (see SI, Figures S7--S8 and Tables S1 and S2).  Although all the time profiles other than the rise of \ce{CH3O} and \ce{HCO} are empirically well described by single or double exponential functions, the observed linear dependence of reciprocal time constants on the laser fluence demonstrates that the chemistry is not dominated by reactions with \ce{CH3OH}.

Instead, the fluence-dependent kinetics indicate the formation of slow rising species such as \ce{^3CH2}, \ce{CH3} and \ce{CH2OH} (as well as other closed-shell molecules) are driven predominantly by radical--radical recombination chemistry where the rate scales directly with the initial radical pool of \ce{CH3O} and H atoms. For example, likely candidates of \ce{CH3} production could be reactions \ref{rxn:MeO-H-methyl} and \ref{rxn:HM-H-methyl}, see section \ref{subsec:results-flux}. Furthermore, we have also explored [\ce{CH3OH}]-dependence on the kinetics (see SI, Figures S9--S19 and Tables S3--S13), which showed a clear deceleration of observed rise/decay kinetics when \ce{CH3OH} is reduced.  Although this behavior is expected, and consistent with both classes of bimolecular reactions outlined above, the rise times of any primary photoproducts should be independent of both \ce{CH3OH} and laser fluence.

Indeed, the rise times of \MeO{} and \HCO{} are always IRF-limited at every [\ce{CH3OH}] and laser fluence, confirming the conclusion that \ce{CH3O} is the only product we observe consistent with assignment as a one-photon primary photoproduct. The decay times of \MeO{} and \HCO{}, being highly reactive free radicals,  become longer as the initial [\ce{CH3OH}] is decreased and as the laser fluence is decreased. We did not attempt to observe \ce{H} (IE = 13.598 eV) or \ce{H2} (IE = 15.426 eV) due to the overwhelming methanol cation signals that would be present at such high photon energies. But based on the work of Wen et al.,\cite{wen_photodissociation_1994} who directly detected H atoms,  we expect H atoms are present after the laser pulse at slightly higher concentration than [\ce{CH3O}]$_0$ due to the secondary photolysis of \ce{CH3O}.  These undetected H atoms are likely to play a significant role in the larger reaction network. Their contribution is further clarified using the kinetic simulations, as described below.

\subsection{Kinetic Simulation and Reaction Flux Analysis}
\label{subsec:results-flux}

The complex, interdependent chemistry observed in the experimental kinetic traces motivates their analysis using a detailed reaction model. We compared the time-dependent concentration simulations with the experimental time traces to test our assignment that all one-photon photodissociated methanol forms \ce{CH3O + H}. The simulations matched the experimental conditions: for example, [\MeOH{}] = \num{3.66e14} \mcc{}, diluted in 10 Torr helium bath gas, with 1.37 \% of the \ce{CH3OH} undergoing photolysis. The simulations, using the mechanism described in Table~\ref{tab:mechanism} and in SI Tables S14--S15, were initialized with experimentally constrained photoproduct concentrations. The observed absolute peak amplitude of HCO of \num{5.14e10} \mcc{} (Table \ref{tab:pepico_rise_decay}) was used to assign approximately 1\% of the photoproducts to \ce{HCO + H2 + H}, formed through a two-photon process to \ref{eq:HCO}, with the remaining 99 \% directly producing \MeO{} + H (\ref{eq:MeO}). Alternative initial photoproduct distributions (including non-zero production for all channels \ref{eq:MeO}--\ref{eq:carbene}) were also explored but did not improve the overall agreement with the observed kinetics. The initial number densities were therefore set to $[\ce{CH3O}]_0 = \num{5.0e12}$, $[\ce{H}]_0 = \num{5.05e12}$, $[\ce{HCO}]_0 = \num{5.0e10}$, and $[\ce{H2}]_0 = \num{5.0e10}$ \mcc{} to compare with the experimental data shown in Figure~\ref{fig:pepico-kinetics}. For each species of interest, we predicted the concentration--time profile using these conditions and also carried out a flux analysis, where the flux through each species ($\mathrm{Flux}_j(t)$) was analyzed to identify the most important sources and sinks for that species. 

\begin{figure*} [!h]
    \centering
    \includegraphics[width=0.9\textwidth]{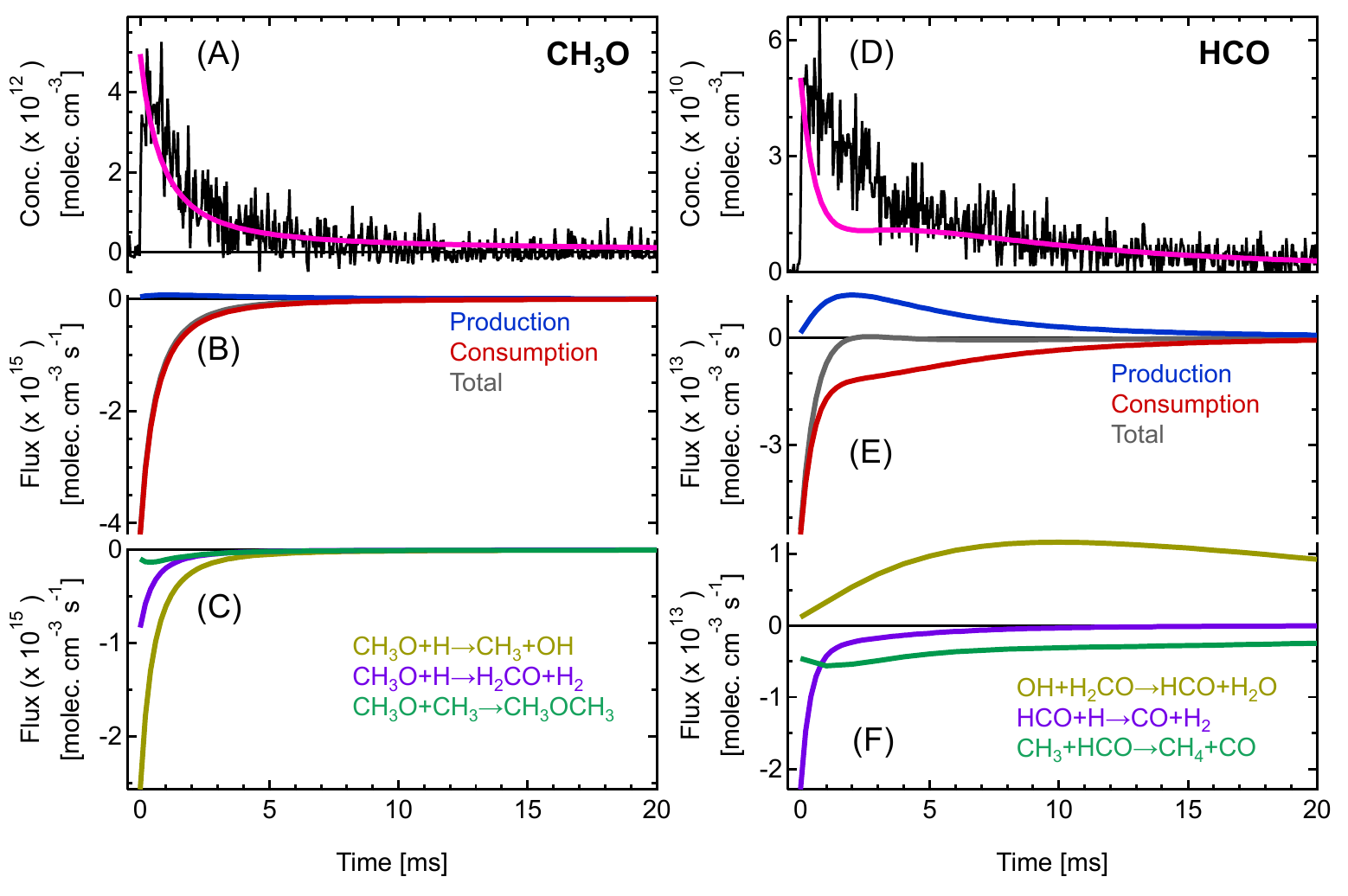}
    \caption{Time-dependent kinetics simulations for \MeO{} and \HCO{} with $[\MeOH]_0$ = \num{3.66e14} \mcc{}. (A) \ce{CH3O+} data (black lines) scaled to match simulated \MeO{}, with (B) total calculated fluxes corresponding to all reactions that produce (blue line) and consume (red line) \MeO{}. In (C) are the top-3 reactions that affect the flux. The same are shown in (D)--(F) for \HCO{}. In the case of \ce{HCO+}, the data represent absolute concentrations and have not been scaled. }
    \label{fig:ch3o-hco-flux}
\end{figure*}

We begin by considering the time dependence of \MeO{}, whose observed IRF-limited rise time identifies it as a primary photoproduct. The absolute photoionization cross section for \MeO{} is not known, so we scaled the experimental \ce{CH3O} time profile to best match the simulated amplitude. The experimental \ce{CH3O} signal decays with a 2.08 ms time constant, which is captured well by our simulated model (Figure~\ref{fig:ch3o-hco-flux}A). Figure~\ref{fig:ch3o-hco-flux}B shows the total fluxes through \MeO{} as a function of time, broken into production and consumption terms, where negative flux denotes consumption of \MeO{}. Consumption of \MeO{} dominates its time dependence after photolytic production. Figure~\ref{fig:ch3o-hco-flux}C shows the three most important reactions controlling \MeO{} flux, all of which consume \MeO{}. Reaction of \MeO{} with its photofragmentation co-product H atom dominates the consumption via reactions \ref{rxn:MeO-H-methyl} and \ref{rxn:MeO-H-form}, with the radical-producing channel \ref{rxn:MeO-H-methyl} being more important. Association of \MeO{} with \methyl{} to form \ce{CH3OCH3} provides the next-largest contribution to \MeO{} consumption via reaction \ref{rxn:MeO-methyl-eth}. Other reactions listed in Tables \ref{tab:mechanism} and S15 contribute only a minor role to the time evolution of \MeO{}. Overall, the kinetic model produces simulated \MeO{} kinetic traces that are in good agreement with the data.  

The other product with an instrument-limited rise is \HCO{}, which we assign to the photodissociation of \MeO{} from a second photon within the 15-ns laser pulse. We convert our HCO coincidence signal to absolute HCO concentration using the known absolute photoionization cross section\cite{savee_valence_2021} of \HCO{} relative to \MeOH{}. Therefore both simulation and experiment are plotted on an absolute scale in Figure~\ref{fig:ch3o-hco-flux}D. After prompt formation, the observed \HCO{} signal decays with a time constant of 4.36 ms---about a factor of two slower than observed for \MeO{}. The simulated decay is faster than that observed in the experiment. The time-dependent flux of \HCO{} shown in Figure~\ref{fig:ch3o-hco-flux}E is dominated by consumption of HCO due to reaction with H (reaction \ref{rxn:HCO-H-HH}) and \methyl{} (reaction \ref{rxn:methyl-HCO})  with a small production contribution from reaction of OH with \form{} (reaction \ref{rxn:form-OH-HCO}), as shown in Figure~\ref{fig:ch3o-hco-flux}F. An important takeaway from the model is that there are very few bimolecular reactions that lead to the formation of \HCO{} radicals, and none that produce \HCO{} at a rate fast enough to explain the instrument-limited rise time observed in the experiment. 

\begin{figure*} [!h]
    \centering
    \includegraphics[width=\textwidth]{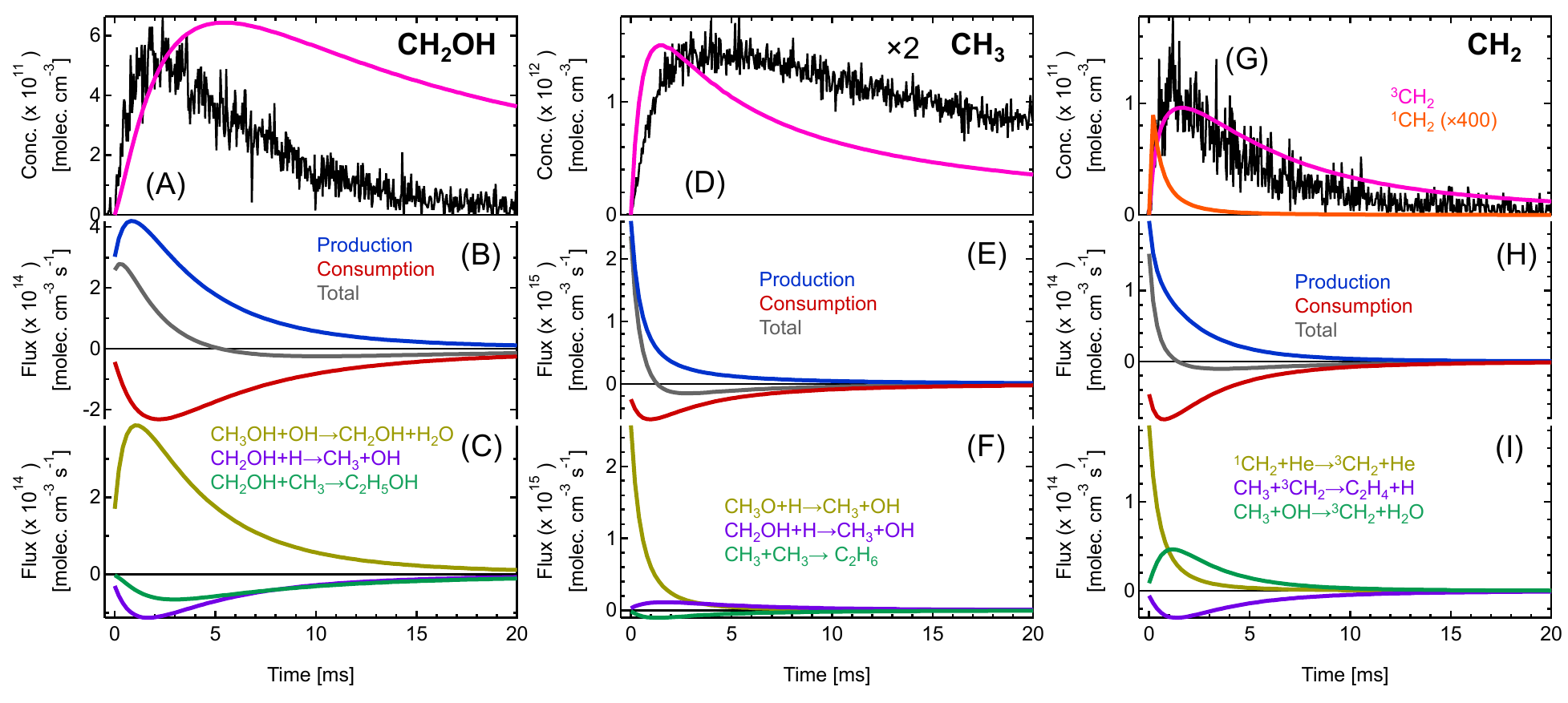}
    \caption{Time-dependent kinetics simulations for \HM{}, \methyl{}, and \methylene{} with $[\MeOH]_0$ = \num{3.66e14} \mcc{}. (A)--(C) Simulated concentrations and fluxes for \HM{}, with experimental \ce{CH2OH+} intensities scaled for comparison. (D)--(F) Simulated concentrations and fluxes for \methyl{}, with experimental \ce{CH3+} intensities converted to absolute \ce{CH3} concentration using the \methyl{} PI cross section, then multiplied by a factor of 2 for comparison. (G)--(I) Simulated concentrations and fluxes for \methylene{}. In (G) the pink line is the concentration--time profile for $^3\methylene{}$ and the orange line is for $^1\methylene{}$ multiplied by a factor of 400. Experimental \ce{CH2+} intensities are scaled for comparison. (H) and (I) are simulated fluxes for $^3\methylene{}$ only. } 
    \label{fig:radicals-flux}
\end{figure*}

Bimolecular reactions launched by the prompt formation of \MeO{}, \HCO{}, and H radicals quickly create a flux of many other reactive species including \HM{}, \methyl{}, and \ce{^3CH2}. The time-dependent data for \HM{} has a rise ($\tau_\mathrm{rise} = 0.97$ ms) that is slower than the instrument-limited rise time, but can be explained by the modeled secondary chemistry shown in Figure~\ref{fig:radicals-flux}A. The flux through \HM{} involves competition between production via reaction \ref{rxn:MeOH-OH-HM} and consumption through reaction with abundant H atoms (reaction \ref{rxn:HM-H-methyl}) or association with \methyl{} to form \ce{C2H5OH} (reaction \ref{rxn:HM-methyl-EtOH}). The kinetics simulation does a reasonable job of capturing the slow rise in \HM{}, but the experimental data decay at a faster rate than predicted by the model.

Methyl radicals were observed quantitatively (coincidence signals converted to absolute concentration), with a measured peak concentration of \num{7.42e11} \mcc{}. We have already noted that reactions \ref{rxn:MeO-H-methyl} and \ref{rxn:MeO-H-form} rapidly consume the \MeO{} and H atoms after they are produced by photofragmentation; the most important product channel (reaction \ref{rxn:MeO-H-methyl}) for this reaction forms \methyl{} and OH radicals. Note that, similar to H atoms, we cannot detect the OH radical co-product in this particular system due to its large AIE(OH) = 13.017 $\pm$ 0.002 eV. Because the simulation overpredicts the \methyl{} peak concentration (\num{1.5e12} \mcc{}) by a factor of 2, we have scaled the experimental trace in Figure~\ref{fig:radicals-flux}D to compare with the simulation. The experimental rise time of \ce{CH3} ($\tau_\mathrm{rise} = 1.20$ ms) is in reasonable agreement with the simulation. In addition to formation via reaction \ref{rxn:MeO-H-methyl}, methyl radicals are also produced as \HM{} is consumed by reaction with H atoms (reaction \ref{rxn:HM-H-methyl}), while recombination of \methyl{} radicals to form \ce{C2H6} (reaction \ref{rxn:methyl-methyl-Et}) provides an important consumption pathway. A large number of additional reactions contribute to the consumption of \methyl{}, although the simulation overpredicts its decay rate.  

The final transient species to be discussed in detail is methylene (Figure~\ref{fig:radicals-flux}G), which we assign to $^3$\methylene{} on the basis of its photoelectron spectrum. We see no experimental evidence for \ce{^1CH2}. The simulated $^3$\methylene{} concentration--time profile is plotted in pink, whereas $^1$\methylene{} is orange. Singlet methylene ($^1$\methylene{}) likely forms very rapidly through reaction \ref{rxn:MeO-H-methylene}. $^1$\methylene{} would be very short-lived in this system and does not accumulate to nearly the same predicted concentrations as $^3$\methylene{}; the simulation for $^1$\methylene{} is multiplied by a factor of 400 in Figure~\ref{fig:radicals-flux}G. $^1$\methylene{} is rapidly converted to $^3$\methylene{} through collisions with the helium bath gas (reaction \ref{rxn:methylene-He}), which is largely responsible for the rapid formation of $^3$\methylene{} that is observed in the experiment. $^3$\methylene{} then decays on a short timescale via reactions with \methyl{} radicals (reaction \ref{rxn:methyl-methylene-Ety}), although the simulation underpredicts this decay rate. 

\begin{figure*} [!h]
    \centering
    \includegraphics[width=\textwidth]{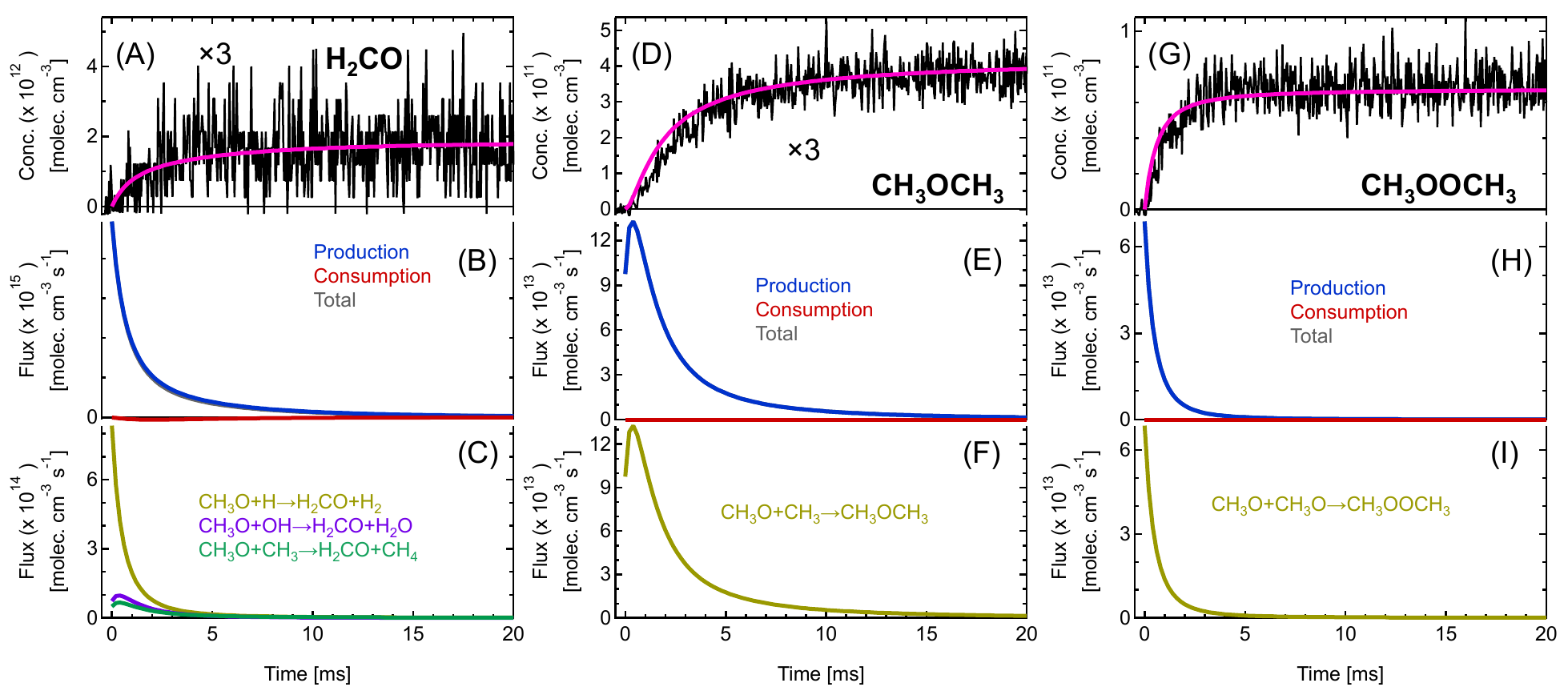}
    \caption{Time-dependent kinetics simulations for \form{}, \ce{CH3OCH3}, and \ce{CH3OOCH3} with $[\MeOH]_0$ = \num{3.66e14} \mcc{}. (A)--(C) Simulated concentrations and fluxes for \form{}, with experimental \ce{H2CO+} intensities converted to absolute concentration using the \form{} PI cross section, then multiplied by a factor of 3 for comparison. (D)--(F) Simulated concentrations and fluxes for \ce{CH3OCH3}, with experimental \ce{CH3OCH3+} intensities converted to absolute concentration using the \ce{CH3OCH3} PI cross section, then multiplied by a factor of 3 for comparison. (G)--(I) Simulated concentrations and fluxes for \ce{CH3OOCH3}, with experimental \ce{CH3OOCH3+} intensities scaled for comparison.} 
    \label{fig:stable}
\end{figure*}

The radical chemistry in the first 10 ms also produces closed-shell products including \form{}, \ce{CH3OCH3}, and \ce{CH3OOCH3} (Figure~\ref{fig:stable}). Formaldehyde (\form{}) forms slowly, as predicted by the kinetic model via several formation mechanisms, to which the H-atom abstraction channel of \ce{CH3O + H -> CH2O + H2} (reaction \ref{rxn:MeO-H-form}) provides the dominant contribution. The simulation overpredicts the observed concentration of \ce{H2CO} by a factor of 3 but reproduces the relative time-profile well. Dimethyl ether (\ce{CH3OCH3}) and dimethyl peroxide (\ce{CH3OOCH3}) both form on the 1--10 ms timescale. The rise time of \ce{CH3OCH3} is about a factor of 2 slower than that of \ce{CH3OOCH3}. Both form via association reactions involving \MeO{} radicals (reactions \ref{rxn:MeO-methyl-eth} and \ref{rxn:MeO-MeO-peroxide}), but the rise of \ce{CH3OCH3} is delayed by the slightly slower production of the \methyl{} radical co-reactant. The peroxide forms largely from \MeO{} self-reaction. The model generally captures the time dependence of both end products well, although the simulation overpredicts the measured plateau concentration of \ce{CH3OCH3} by a factor of 3.  

\section{Discussion} \label{sec:discussion}

The experimental and modeling results presented here provide strong evidence that the 193-nm photodissociation of \MeOH{} produces almost exclusively the \ce{CH3O + H} product channel (\ref{eq:MeO}). At the low pressure (10 Torr) of the present experiments, the 8-$\mu$s TR-PEPICO time resolution is sufficient to differentiate prompt photolytic products---formed on the picosecond timescale\cite{wen_photodissociation_1994}---from secondary formation via subsequent reactions that occur over the following 10 ms. Any species with an instrument-limited rise time (at all methanol concentrations) in our experiments is assigned to form via photodissociation, not bimolecular chemistry. We experimentally observe only two species with instrument-limited rise times: \MeO{} and \HCO{}, with the formyl radical arising from secondary photodissociation of \ce{CH3O}. We observe no direct photolytic production of \HM{}, \methyl{}, \methylene{}, or \form{} in these experiments although each of those species is thermodynamically accessible in this system. If dissociation occurred after internal conversion to the ground electronic state, the expectation for a statistical dissociation is that the weaker bonds, \ce{C-O} or \ce{C-H}, are the most likely to break; however, our observation of dominant \MeO{} formation via \ce{O-H} bond scission (a much stronger bond) is consistent with previous experimental\cite{satyapal_dissociation_1989,wen_photodissociation_1994} and theoretical\cite{kassab_theoretical_1983,buenker_photolysis_1984,kayanuma_theoretical_2019,cigrang_modeling_2024} determinations that the photodissociation occurs on a repulsive excited electronic state rather than on the hot ground state after internal conversion. 

Fluence-dependent experiments support the interpretation that \MeO{} is formed upon absorption of a single photon, whereas \HCO{} forms via a sequential two-photon process. Based on the quantitative concentration we extract for \HCO{}, we can set an upper limit that at most 1 \% of the dissociated methanol leads to HCO production.  Given the observed time profiles of all other products, we assume the remainder of photodissociated methanol produces \ce{CH3O + H}. This observation is consistent with past work that showed that \MeO{} production was the dominant channel via the detection of its H-atom co-product,\cite{satyapal_dissociation_1989,cigrang_modeling_2024} but suggests the quantum yield for this channel is larger than $0.86\pm0.10$.\cite{satyapal_dissociation_1989}  

The quantitative measurements of \methyl{} and \form{} place particularly strong constraints on their possible contributions as primary photofragments. Under the conditions represented in the main text, approximately 1.37 \% of the initial \ce{CH3OH} concentration of \num{3.66e14} \mcc{} is photodissociated, corresponding to approximately \num{5.0e12} photofragmented \MeOH{} molecules cm$^{-3}$. A 20 \% branching fraction to \ce{H2CO + H2}, as inferred from early bulk-photolysis measurements,\cite{hagege_photochimie_1965,hagege_collision-induced_1968} would therefore produce approximately \num{1e12} \mcc{} of \ce{H2CO} in less than 10 $\mu$s. This concentration is larger than the maximum \form{} concentration of \num{5.72e11} \mcc{} observed here experimentally.  Furthermore, the measured \ce{H2CO} rise time of $1.74\pm0.29$ ms conclusively rules out its assignment as a primary photoproduct. A similar argument can be made for the \ce{CH3 + OH} channel. A branching fraction of 12 \%, from previous work,\cite{widicus_weaver_laboratory_2017} would correspond to approximately \num{6.0e11} \mcc{} of \methyl{} formed promptly under these conditions. This value is approximately 80 \% of the maximum \methyl{} concentration measured experimentally (\num{7.42e11} \mcc{}), yet no corresponding prompt component is observed. Instead, \ce{CH3} appears with a $1.20\pm0.02$ ms rise that is well reproduced through the secondary radical chemistry in the kinetic model. Thus, primary yields of \ce{H2CO} or \ce{CH3} approaching the previously proposed values are incompatible with both the absolute concentrations and temporal behavior measured under our experimental conditions. 

Although the absence of an absolute photoionization cross section prevents an equivalent quantitative analysis for \HM{}, its time dependence provides a strong independent constraint. Previous rotational-spectroscopy measurements tentatively assigned as much as 53 \% of the photoproduct yield to \HM{}.\cite{widicus_weaver_laboratory_2017} In the present experiments, however, the isomer-resolved \HM{} signal exhibits a clear $0.97\pm0.04$ ms rise rather than prompt formation. The kinetic model, when initialized without \HM{} as a photoproduct, reproduces the delayed production of \HM{} formed mainly through the secondary reaction \MeOH{} + OH (reaction~\ref{rxn:MeOH-OH-HM}). Lacking a photoionization cross section for \ce{CH2OH} prohibits an absolute constraint on its yield, but the observed temporal behavior provides no evidence for any primary \ce{CH2OH + H} contribution under our conditions, in agreement with Satyapal's partially deuterated experiments.\cite{satyapal_dissociation_1989} The same can be said for any product channel producing \methylene{}. Although we conclude that \ce{CH3O + H} is by far the dominant one-photon photodissociation pathway, in our previous work we directly observed a minor channel of prompt formation of hydroxymethylene (\ce{HCOH}) following 193-nm photolysis of methanol, \cite{hockey_direct_2024} consistent with the energetically accessible \ce{HCOH + H2} channel (reaction~\ref{eq:carbene}). Our prior study was not able to identify a quantitative branching fraction for this pathway, but its observation demonstrates that at least one minor primary channel accompanies the dominant \ce{CH3O + H} pathway. Based on \ce{HCOH+} signal levels observed in our prior work, the yield of \ref{eq:carbene} is most certainly very small. 

The kinetic model used here should be interpreted primarily as a framework for testing the consistency of the observed temporal behavior with the coupled secondary reaction network, rather than as a uniquely determined quantitative mechanism. Although the model reproduces many of the principal experimental trends, quantitative discrepancies remain. For example, the simulation overpredicts the peak \methyl{} concentration by a factor of two and the \form{} concentration by a factor of three, while the simulated decay rates of several transient species differ somewhat from experiment. These discrepancies are to be expected given the surprising uncertainty of the available kinetic data. The mechanism contains rate coefficients drawn from measurements, evaluated kinetics databases, theoretical calculations, and estimates; for several radical--radical reactions, the available literature values have large uncertainties or are reported only as upper limits. Many rates are ultimately derived from combustion evaluations developed for substantially different pressures or temperatures. Consequently, agreement between an individual simulated and experimental concentration profile should not be interpreted as validation of every elementary rate coefficient. Instead, the value of the model lies in the reaction-flux analysis and in its ability to test whether the observed ordering and timescales of product formation can arise from plausible secondary chemistry initiated by primary \ce{CH3O + H} formation. In particular, the model identifies rapid pathways capable of producing \HM{}, \methyl{}, \ce{^3CH2}, and \form{} on the experimentally observed millisecond timescale without requiring any of these species to be initialized as primary photoproducts. The correspondence between these predicted secondary formation timescales and the experimentally observed delayed rises is therefore more significant for the present analysis than quantitative agreement in their absolute concentrations.

Although detection of H atoms was not possible in the present work due to the high ionization energy of H, it is noteworthy that we successfully observed \MeO{} via TR-PEPICO, in particular separating its signal from that of its structural isomer \HM{}. This outcome highlights the value of TR-PEPICO as a universal, time-resolved, isomer-specific method to interrogate complex chemistry in collisional environments.  Even in the absence of quantitative concentration profiles of \MeO{}, observation of \ce{CH3OCH3} and \ce{CH3OOCH3} provides strong corroboration for the dominant role of methoxy radical in this system. Dimethyl ether, for which the absolute cross section is known, forms only through the reaction of \ce{CH3O + CH3}, although its quantitative observation in our system is overpredicted by a factor of three in our simulation. The observation of these \MeO{}-derived secondary products, together with the lack of any other one-photon signals with temporal instrument-response-function-limited rise times, strongly supports the conclusion that \MeO{} radicals form with nearly 100 \% quantum yield from \MeOH{} photolysis at 193 nm. 

\section{Conclusion} \label{sec:conclusion}

Previous investigations of methanol photodissociation at 193 nm reached conflicting descriptions of the primary photodissociation process.  Whereas dynamics experiments under collisionless conditions\cite{satyapal_dissociation_1989, wen_photodissociation_1994} provided clear dynamical signatures of ultrafast dissociation yielding \ce{CH3O + H}, these techniques detected only hydrogen atoms, leaving uncertainty as to other potential product channels.  More-universal detection approaches\cite{hagege_photochimie_1965,hagege_collision-induced_1968,widicus_weaver_laboratory_2017} invoked a range of other primary photodissociation products, but lacked sufficient time resolution to distinguish primary photodissociation from secondary bimolecular reactions under collisional conditions.  Our work uses multiplexed methods to provide near-universal, time-resolved detection of the reactive chemistry following 193-nm photodissociation of methanol under collisional conditions.  Although our 8-$\mu$s temporal resolution is insufficient to follow the primary bond breaking event in real time, it is sufficient, at the low pressure of 10 Torr, to clearly identify species that must arise from bimolecular chemistry, providing new insights into this complex chemical reaction network. Importantly, the photoelectron imaging capability of TR-PEPICO, combined with algebraic separation of the coincidence signals, allowed us to resolve the distinct time-dependent profiles of the two \mz{} 31 isomers, \MeO{} and \HM{}, directly establishing their different formation timescales. Aside from \ce{CH3O}, we assign all detected species from one-photon excitation to secondary chemistry dominated by radical--radical reactions, with additional confirmation provided by experiments that vary methanol concentration and laser fluence.

To test our conclusions of the primary photodissociation product channels, we constructed a chemical kinetic model that simulates the ensuing bimolecular chemistry following photodissociation.  Given the extent of the reaction network, we selected the best available literature values for the rate coefficients in the model and did not attempt to optimize them to improve agreement with experiment. The initialization of the model with a 99\% photodissociation yield to \ce{CH3O + H} provides reasonable agreement with the experimental time profiles, but also provides evidence that either the model is incomplete or that some of the rate coefficients are incorrect.

Nevertheless, the combined experiment and modeling provide strong evidence that nearly all photodissociation events involve \ce{O-H} bond scission, leading to the formation of \MeO{} + H, suggesting that Satyapal's 193-nm quantum yield for this channel of $0.86 \pm 0.10$ is an underestimate.  This nearly exclusive breaking of the strongest bond in methanol, together with the previously observed anisotropic angular distribution of the H atom photoproduct,\cite{wen_photodissociation_1994} argues against any significant participation of dissociation on the ground state potential energy surface after internal conversion.  Instead, the evidence from 193-nm excitation points to rapid \ce{CH3OH} dissociation on a repulsive excited state potential energy surface. 

Our results disagree with previous theoretical and experimental results that propose primary \ce{C-O} and \ce{C-H} bond breaking following 193 nm excitation.  Instead, the other observed species such as \HM{}, \methyl{}, \ce{^3CH2}, and \form{} are the result of rapid bimolecular chemistry initiated by the prompt production of \MeO{} and H under these conditions, and are not themselves primary photoproducts.

\begin{acknowledgement}

The authors gratefully acknowledge Drs. Raghu Sivaramakrishnan and Ahren W. Jasper from Argonne National Laboratory for supplying unpublished rate coefficients and improving our kinetic model. The authors thank Dr. Stephen Klippenstein for helpful discussions regarding the chemistry of methanol photodissociation in a collisional environment. We also thank Mr. Jared Echternach for excellent technical support of the TR-PEPICO experimental apparatus.  This material is based upon work supported by the National Science Foundation under Grant No. 2154055. This material is based upon work supported by the Division of Chemical Sciences, Geosciences and Biosciences, Office of Basic Energy Sciences (BES), US Department of Energy (USDOE). Sandia National Laboratories is a multimission laboratory managed and operated by National Technology and Engineering Solutions of Sandia, LLC, a wholly owned subsidiary of Honeywell International, Inc., for the USDOE’s National Nuclear Security Administration under contract DE-NA0003525. This paper describes objective technical results and analysis. Any subjective views or opinions that might be expressed in the paper do not necessarily represent the views of the USDOE or the US Government. This research used resources of the Advanced Light Source, which is a USDOE Office of Science User Facility under Contract No. DE-AC02-05CH11231.

\end{acknowledgement}

\begin{suppinfo}

TR-PEPICO mass-resolution and time-response characterization; additional photoelectron spectra; laser-fluence- and methanol-concentration-dependent kinetic traces and fitted parameters; mathematical treatment for extraction of isomer-specific kinetics and Gaussian-convolved kinetic fitting; complete tabulation of reactions, rate coefficients, and references used in the kinetic model.

\end{suppinfo}

\bibliography{editable}

\end{document}